%% file: main.tex
\documentclass[a4paper,UKenglish,cleveref,autoref,thm-restate,numberwithinsect]{lipics-v2021}

\pdfoutput=1
\hideLIPIcs 

\usepackage{amsmath,amssymb,mathtools}
\usepackage{tikz}
\usetikzlibrary{arrows.meta,positioning,calc,shapes.geometric,decorations.pathreplacing}
\usepackage{booktabs,needspace}

\hypersetup{hypertexnames=false}
\input{macros}

\title{Countable Unions of Positional \texorpdfstring{$\bPi{3}$}{Π⁰₃} Objectives\texorpdfstring{\\}{ }and a \texorpdfstring{$\bSigma{4}$}{Σ⁰₄}-Complete Example}
\titlerunning{Countable Unions of Positional Objectives}

\author{Yixuan Sun}{Kean University, Union, NJ, USA}{sunyixua@kean.edu}{}{}

\authorrunning{Y. Sun}
\Copyright{Yixuan Sun}



\supplementdetails[subcategory={Lean~4}, linktext={github.com/Lampese/positional-union}]{Software}{https://github.com/Lampese/positional-union}

\nolinenumbers

\begin{document}
\hypersetup{pdfsubject={}}

\maketitle

\begin{abstract}
Let $(W_i)_{i\in\N}$ be prefix-independent $\bPi{3}$ objectives over a common discrete alphabet. If each $W_i$ is positional for Eve on all set-sized arenas, then their union is uniformly positional on all such arenas. The disjunct witnessing a win may depend on the play. For each component we represent membership by divergence of a height on finite histories. A graph without the required certificate would contain one path returning to a fixed height in each component infinitely often. A construction on blocks of at least two moves yields a positional strategy over the original alphabet, without a neutral-letter assumption.

As an application, whenever Eve can force one of countably many integer scores to tend to $+\infty$, she can do so positionally. Three letters suffice for a $\bSigma{4}$-complete instance of this disjunction, and every binary instance belongs to $\bPi{3}$. For the same three-letter objective Adam can require infinite memory on a finite arena. Lean~4 verifies positionality for integer scores, the Borel bounds, the opponent-memory examples and selected lemmas of the closure proof.
\end{abstract}

\input{sections/01-intro}
\input{sections/02-prelim}
\input{sections/03-union-targets}
\input{sections/04-block-transfer}
\input{sections/03-borel}
\input{sections/08-discussion}

\input{sections/09-ai-disclosure}

\clearpage
\bibliography{refs}

\clearpage
\appendix
\input{sections/04-finite-lists}
\input{sections/appendix}

\end{document}

%% file: macros.tex
\newcommand{\N}{\mathbb{N}}
\newcommand{\Z}{\mathbb{Z}}

\newcommand{\bSigma}[1]{\mathbf{\Sigma}^{0}_{#1}}
\newcommand{\bPi}[1]{\mathbf{\Pi}^{0}_{#1}}
\newcommand{\bDelta}[1]{\mathbf{\Delta}^{0}_{#1}}

\newcommand{\Wexists}{W_{\exists}}
\newcommand{\SumToInf}{\mathsf{SumToInfinity}}
\newcommand{\Cthree}{C_{3}}

\newcommand{\Cunit}{C_{\mathrm{unit}}}
\newcommand{\wunit}{w^{\mathrm{unit}}}

\newcommand{\src}{\mathrm{src}}
\newcommand{\tgt}{\mathrm{tgt}}
\newcommand{\lbl}{\mathrm{lbl}}

\newcommand{\Vwin}{V_{\mathrm{win}}}
\newcommand{\wt}{\mathrm{wt}}

\newcommand{\TargetProperty}{\mathsf{T}}
\newcommand{\Cuts}{\operatorname{Cuts}}
\newcommand{\weakCut}[1]{\mathrel{\rightsquigarrow_{#1}}}
\newcommand{\strongCut}[1]{\mathrel{\Rrightarrow_{#1}}}

%% file: sections/01-intro.tex
\section{Introduction}
\label{sec:intro}

How much memory does Eve need to win a disjunction when every disjunct individually admits positional strategies? Even two integer scores illustrate the difficulty. Suppose both start at zero and Adam's first move, of weight $(0,0)$, chooses between two vertices with forced self-loops. Each traversal of the left loop adds $(1,0)$ to the scores, and each traversal of the right loop adds $(0,1)$. Eve wins the objective \emph{some score tends to $+\infty$} from the starting vertex. For either fixed score, Adam can keep it at zero. A strategy for the disjunction must therefore allow the witnessing component to depend on the play.

We work with two-player zero-sum games on edge-labelled directed graphs~\cite{FijalkowEtAl2025}. At each vertex its owner chooses an outgoing edge. The resulting infinite word belongs to $C^\omega$ for a discrete alphabet $C$. An objective is \emph{prefix-independent} if adding any finite prefix preserves membership in both directions. A positional strategy fixes one outgoing edge per Eve vertex. It wins \emph{uniformly} if it wins from every vertex from which Eve has any winning strategy.

\begin{theorem}[Countable unions of positional $\bPi{3}$ objectives]\label{thm:main}
Let $C$ be any discrete alphabet. Suppose each $W_i\subseteq C^\omega$, $i\in\N$, is prefix-independent, belongs to $\bPi{3}$, and is positional for Eve on every set-sized arena over $C$. Then $V=\bigcup_{i\in\N}W_i$ is uniformly positional for Eve on every such arena.
\end{theorem}

Theorem~\ref{thm:main} gives a countable-union form of Kopczy\'nski's conjecture for $\bPi{3}$ components~\cite{Kopczynski2006,Kopczynski2008Thesis,CasaresOhlmannSkrzypczakWalukiewicz2025}. In particular, Theorem~\ref{thm:main} establishes the union-closure property asked about by Ohlmann and Skrzypczak~\cite{OhlmannSkrzypczak2026} for prefix-independent $\bDelta{3}$ components, even for countable unions. On arbitrary arenas, Ohlmann and Skrzypczak prove the corresponding result for $\bSigma{2}$ components over a countable alphabet when each admits a strongly neutral letter, which may differ between components~\cite{OhlmannSkrzypczak2026}. Casares and Ohlmann prove a finite-union result for $\mathrm{BC}(\bSigma{2})$ in games with neutral transitions~\cite{CasaresOhlmann2025ICALP}. Colour-increasing unions allow countably many alphabets under an agreement condition on their restrictions~\cite{CasaresOhlmannSkrzypczakWalukiewicz2025}. Here all components use the same alphabet, with arbitrary overlaps. We require positionality of each component on infinite arenas as well as finite ones. Kozachinskiy's counterexample assumes positionality only on finite arenas~\cite{Kozachinskiy2024}.

\subparagraph*{A complete objective on three letters.}
The union belongs to $\bSigma{4}$ by definition of the Borel hierarchy. To see that this bound can be attained, let $w_i:C\to\Z$, let $S_i^a(n)=\sum_{t<n}w_i(a_t)$, and put
\[
  \Wexists=\{a\in C^\omega\mid \exists i\in\N,\ S_i^a(n)\to+\infty\}.
\]
\begin{corollary}[Integer scores and three-letter completeness]\label{cor:score-disjunction}
For every countable family of integer weights, $\Wexists$ is uniformly positional on every set-sized arena. On $\Cthree=\{a,b,c\}$ the weights $w_i(a)=i^2$, $w_i(b)=-2i$, $w_i(c)=1$ for $i\ge1$ give a $\bSigma{4}$-complete instance under continuous reductions from Baire space.
\end{corollary}
\begin{proof}
For a fixed $i$, relabel each edge $e$ by $w_i(\lbl(e))$. Histories still record the same edges and the same players choose at every vertex. Positionality for this component follows from the single-score $\SumToInf$ theorem of Casares, Ohlmann, and Vandenhove~\cite{CasaresOhlmannVandenhove2024}. Its objective is the continuous letterwise preimage of their $\bPi{3}$ set, and a finite prefix shifts the sums by a constant. Apply Theorem~\ref{thm:main}. Theorem~\ref{thm:three-letter-complete} supplies the stated reduction.
\end{proof}

For this complete three-letter objective $W_3$, Adam can require infinite memory on a finite arena (Proposition~\ref{prop:three-letter-memory}). On finite arenas with $n\ge1$ vertices, $2n-1$ is the least $k$ for which the first $k$ coordinates of this instance always determine Eve's winning region (Corollary~\ref{cor:three-letter-cutoff}).

\subparagraph*{Proof of the union theorem.}
Each $\bPi{3}$ test admits a natural-number height on finite histories that tends to infinity exactly on the words passing the test. To refute every test along one play we need, for each $i$, a height $q_i$ to which that play returns infinitely often. The return times for different $i$ can be disjoint. Section~\ref{sec:union-targets} works with well-ordered monotone targets~\cite{ColcombetFijalkowGawrychowskiOhlmann2022,Ohlmann2023UniversalGraphs,CasaresOhlmann2025Memory}. Nested initial segments of a target let us restrict to a new height slice while retaining all the earlier return requirements. Failure to obtain a target for the union would then produce a path failing every component.

Section~\ref{sec:block-transfer} obtains the required targets from ordinary positionality without assuming a neutral letter by grouping moves into blocks of length at least two. The first letter of a block lets Eve choose a state, and the remaining letters let Adam choose the continuation. On returning to the original arena, block ranks first fix Eve's choices at vertices separated by at least two moves. Two copies of the arena reduce the choices at each vertex to at most two. We fix the remaining choices in finitely many stages and test each resulting play on a one-player chain.

\subparagraph*{How three letters attain the Borel bound.}
For a discrete alphabet, the condition defining $\Wexists$ reads $\exists i\,\forall B\,\exists N\,\forall n \ge N,\ S_i^a(n) \ge B$. The final inequality depends only on a finite prefix, giving a $\bSigma{4}$ upper bound.
The single-score objective $\SumToInf$ is $\bPi{3}$-complete~\cite{CasaresOhlmannVandenhove2024}. The three-letter instance of Corollary~\ref{cor:score-disjunction} settles the $\bSigma{4}$ case of the question whether every Borel level admits a complete positional objective~\cite{CasaresOhlmannVandenhove2024,CasaresOhlmannSkrzypczakWalukiewicz2025}.

The three-letter weights let us write a prescribed matrix entry $x$ into a chosen coordinate $i$. After $t$ occurrences of $a$, $it$ of $b$, and $i^2t+x$ of $c$, the score in coordinate $j$ is $t(i-j)^2+x$. Coordinate $i$ reads exactly $x$, and all other coordinates read at least $t+x$. Between such endpoints we place the positive letters $a,c$ before the negative letter $b$, keeping every score at least as high as its lower endpoint. Letting $t$ grow as we visit all matrix entries makes a score tend to $+\infty$ exactly when its row does.
Every instance on at most two letters belongs to $\bPi{3}$ (Proposition~\ref{prop:binary-pi03}), so three letters are minimal for $\bSigma{4}$-completeness within this family. A countable alphabet also realizes completeness using only unit updates to one coordinate at a time (Section~\ref{sec:borel}).

\subparagraph*{Related work.}
Borel determinacy gives winning strategies for Borel objectives~\cite{Martin1975}. Both players have positional strategies for parity on arbitrary arenas~\cite{EmersonJutla1991,Mostowski1991,Zielonka1998} and for mean-payoff and total-payoff on finite arenas~\cite{EhrenfeuchtMycielski1979,GimbertZielonka2004,GimbertZielonka2005}. For prefix-independent objectives, bi-positionality on arbitrary arenas essentially characterizes parity~\cite{ColcombetNiwinski2006}. Memory requirements for quantitative objectives on infinite arenas depend on the payoff condition~\cite{BoseEtAl2024}.
For Eve alone, positionality has been characterized for open and closed objectives~\cite{ColcombetFijalkowHorn2024,CasaresOhlmann2026} (and for regular reachability objectives~\cite{BouyerFijalkowRandourVandenhove2023}), for prefix-independent $\bSigma{2}$ objectives with a strongly neutral letter over countable alphabets~\cite{OhlmannSkrzypczak2026}, for deterministic B\"uchi automata~\cite{BouyerCasaresRandourVandenhove2024}, and for all $\omega$-regular objectives~\cite{CasaresOhlmann2026}, which belong to $\bDelta{3}$~\cite{BuchiLandweber1969}. Related work studies finite-memory determinacy on infinite graphs~\cite{BouyerRandourVandenhove2023}.
At the third Borel level, Gr\"adel and Walukiewicz proved bi-positionality of vertex-labelled min-parity with countably many priorities~\cite{GradelWalukiewicz2006}. Infinite lexicographic products yield positional edge-labelled objectives complete for $\bSigma{3}$ and for levels of the difference hierarchy over $\bSigma{2}$~\cite{CasaresOhlmannSkrzypczakWalukiewicz2025,Kechris1995}. By contrast, combining $\bPi{3}$ objectives via pairwise disjoint $\bSigma{3}$ branch selectors stays within $\bDelta{4}$ (Appendix~\ref{app:topology}); in particular, for $W_3$, no family of pairwise disjoint $\bSigma{3}$ sets in $\Cthree^\omega$ can select a witnessing diverging coordinate, as this would place $W_3$ in $\bDelta{4}$, contradicting Theorem~\ref{thm:three-letter-complete}.

Section~\ref{sec:finite-arenas} establishes the finite-arena opponent-memory bounds and coordinate cutoff for $\Wexists$ and $W_3$, and Section~\ref{sec:formalization-open} states the remaining open problems. Appendix~\ref{sec:finite-lists} gives an independent direct proof of positionality for integer scores, and Appendix~\ref{app:omitted} collects the omitted topological proofs for Section~\ref{sec:borel}.

%% file: sections/02-prelim.tex
\section{Preliminaries}
\label{sec:prelim}

We fix notation for labelled multigraphs, two-player game arenas, prefix-independent objectives, and monotone ordered targets used throughout Sections~\ref{sec:union-targets} and~\ref{sec:block-transfer}.

\subsection{Labelled Multigraphs, Arenas, and Prefix-Independent Objectives}

Let $C$ be an arbitrary discrete set, called the \emph{alphabet}. In the product topology on $C^\omega$, $[s]$ is the cylinder of words extending $s\in C^*$. A $\bPi{3}$ set is a countable intersection of countable unions of closed sets. We work in ZFC.
A \emph{$C$-labelled directed multigraph} is a tuple $G = (V, E, \src, \tgt, \lbl)$ where $V$ and $E$ are sets of vertices and edges, $\src, \tgt : E \to V$ assign source and target vertices, and $\lbl : E \to C$ assigns edge labels.
We write $v \xrightarrow{a} u$ (or $e : v \xrightarrow{a} u$) when $\src(e) = v$, $\tgt(e) = u$, and $\lbl(e) = a$.
A \emph{finite path} from $x$ to $y$ is a finite sequence of edges $e_0, \dots, e_{n-1}$ with $\src(e_0) = x$, $\tgt(e_{n-1}) = y$, and $\tgt(e_t) = \src(e_{t+1})$ for $t < n - 1$; the empty path at $x$ has length $0$.
We write $x \rightsquigarrow_G y$ if a finite path from $x$ to $y$ exists.
An \emph{infinite path} $\pi$ in $G$ consists of sequences $(v_n)_{n \in \N}$ in $V$ and $(e_n)_{n \in \N}$ in $E$ with $\src(e_n) = v_n$ and $\tgt(e_n) = v_{n+1}$ for all $n \in \N$; its \emph{label word} is $\lbl(\pi) = (\lbl(e_n))_{n \in \N} \in C^\omega$.
Given a subset $S \subseteq V$, the \emph{induced subgraph} $G[S]$ keeps vertices in $S$ and edges with both endpoints in $S$.
For $v \in V$, the \emph{reachable cone} $G[v]$ is the induced subgraph on $\{u \in V \mid v \rightsquigarrow_G u\}$.
A multigraph $G$ \emph{satisfies} an objective $W \subseteq C^\omega$, written $G \models W$, if $\lbl(\pi) \in W$ for every infinite path $\pi$ in $G$.

A \emph{(set-sized) arena} over $C$ is a $C$-labelled multigraph $A = (V, E, \src, \tgt, \lbl)$ together with a vertex partition $V = V_E \sqcup V_A$ into Eve's and Adam's vertices such that every vertex has at least one outgoing edge (no sinks).
A \emph{finite history} from $v_0$ to $v$ is a finite path $h$ from $v_0$ to $v$ in $A$; we write $\mathrm{Hist}_A(v_0, v)$ for the set of such histories and $\lbl(h) \in C^*$ for the finite word of edge labels along $h$.
A \emph{(general) strategy} for Eve is a map $\sigma$ assigning to every $v_0 \in V$, $v \in V_E$, and $h \in \mathrm{Hist}_A(v_0, v)$ an outgoing edge $\sigma(h) \in E$ with $\src(\sigma(h)) = v$.
A \emph{positional strategy} for Eve is a map $\tau$ assigning to every $v \in V_E$ an outgoing edge $\tau(v) \in E$ with $\src(\tau(v)) = v$; it induces the general strategy $\sigma_\tau(h) = \tau(v)$ for $h \in \mathrm{Hist}_A(v_0, v)$.
A finite history $h$ (respectively, an infinite play $\pi = (v_n, e_n)_{n \in \N}$) is \emph{$\sigma$-consistent} if $e_n = \sigma(h_n)$ whenever $v_n \in V_E$, where $h_n$ is the length-$n$ prefix of $h$ (respectively, $\pi$).
A strategy $\sigma$ \emph{wins for $W$ from $v_0$} if $\lbl(\pi) \in W$ for every $\sigma$-consistent infinite play $\pi$ starting at $v_0$.
Eve's \emph{winning region} $\Vwin(A, W)$ consists of all $v_0 \in V$ from which Eve has some winning strategy.
An objective $W \subseteq C^\omega$ is \emph{uniformly positional for Eve on $A$} if there exists a single positional strategy $\tau$ for Eve that wins for $W$ from every $v_0 \in \Vwin(A, W)$.
We say $W$ is \emph{uniformly positional} if it is uniformly positional for Eve on every set-sized arena over $C$.

An objective $W \subseteq C^\omega$ is \emph{prefix-independent} if for every finite word $u \in C^*$ and infinite word $a \in C^\omega$, we have $ua \in W \iff a \in W$.
For these objectives, pointwise positionality implies uniform positionality. Well-order one positional strategy for each winning start and at each winning vertex use the first strategy winning there. From a vertex where a strategy wins, it also wins at every successor consistent with it, by prefix independence. The chosen index is therefore nonincreasing along each resulting play. It eventually stabilizes and the remaining suffix follows a winning strategy. Outside the winning region complete the strategy arbitrarily.

\subsection{Ordered Targets}

An \emph{ordered target} over $C$ is a tuple $(U, \le, E_U)$ where $(U, \le)$ is a linearly ordered set and $E_U \subseteq U \times C \times U$ is a labelled edge relation; we write $u \xrightarrow{a}_U u'$ for $(u, a, u') \in E_U$.
The target is \emph{well-ordered} if $(U, \le)$ is well-founded, \emph{target-down monotone} if $x \xrightarrow{a}_U y$ and $y' \le y$ imply $x \xrightarrow{a}_U y'$, and \emph{monotone} if additionally $x \le x'$ and $x \xrightarrow{a}_U y$ imply $x' \xrightarrow{a}_U y$.
It is \emph{$W$-sound} if every infinite path $u_0 \xrightarrow{a_0}_U u_1 \xrightarrow{a_1}_U \cdots$ in $U$ satisfies $a_0 a_1 \dots \in W$.
A \emph{homomorphism} from a $C$-labelled multigraph $G$ to $(U, \le, E_U)$ is a vertex map $\varphi : V(G) \to U$ such that $\varphi(\src(e)) \xrightarrow{\lbl(e)}_U \varphi(\tgt(e))$ for every edge $e \in E(G)$.
Call a well-ordered, monotone, $W$-sound target a \emph{$W$-target}. Write $\TargetProperty(W)$ when every set-sized graph satisfying $W$ admits a homomorphism to some $W$-target. Auxiliary graphs and targets may have sinks.

For any prefix-independent objective $W$, the property $\TargetProperty(W)$ implies uniform positionality on every set-sized arena via minimum-history strategy compression (recorded in Appendix~\ref{sec:finite-lists}, Lemma~\ref{lem:strategy-compression}, where it is used for the direct integer-score proof).
A converse is known in the presence of a strongly neutral letter~\cite{Ohlmann2023UniversalGraphs,CasaresOhlmannSkrzypczakWalukiewicz2025}.
Because Theorem~\ref{thm:main} assumes no neutral letter, Section~\ref{sec:block-transfer} instead builds targets over an alphabet of blocks of length at least two and returns to single moves directly via separated restarts.

%% file: sections/03-union-targets.tex
\newpage
\section{Countable Unions for Objectives with Ordered Targets}
\label{sec:union-targets}

\begin{theorem}[Union of objectives admitting ordered targets]\label{thm:union-targets}
Let $W_i\subseteq C^\omega$, $i\in\N$, be prefix-independent $\bPi{3}$ objectives and let $V=\bigcup_i W_i$. If $\TargetProperty(W_i)$ holds for every $i$, then $\TargetProperty(V)$ holds.
\end{theorem}

The height of a finite history will record progress towards one component. To witness failure for this component it suffices to preserve infinitely many visits to one height. We first construct certificates that keep such a return requirement when a new component is introduced.

\subsection{Heights, Certificates, and Cuts}

\begin{lemma}[Reading a component by its heights]\label{lem:component-height}
For \(U\in\bPi{3}(C^\omega)\) there is \(h:C^*\to\N\) with
\(x\in U\) iff \(h(x{\upharpoonright}n)\to\infty\).
\end{lemma}
\begin{proof}
Write \(U=\bigcap_{i\in\N}\bigcup_{j\in\N} F_{ij}\), where the \(F_{ij}\) are closed.
For a prefix \(s\) of length \(n\) let
\[
 k_i(s)=\min\bigl(\{j\le n:[s]\cap F_{ij}\ne\emptyset\}\cup\{n+1\}\bigr).
\]
Along increasing prefixes of \(x\), this is nondecreasing. It is bounded
iff \(x\in\bigcup_j F_{ij}\). Indeed, membership in \(F_{ij}\) bounds it
by \(j\) for \(n\ge j\). Conversely, stabilization at \(j\) implies that
every sufficiently long prefix cylinder meets \(F_{ij}\), so \(x\in F_{ij}\).
Let \(h(\epsilon)=0\). For \(s\ne\epsilon\) of length \(n\) with immediate
prefix \(s^-\), take the minimum of \(n\) and those \(i<n\) with
\(k_i(s)>k_i(s^-)\). The height tends to infinity exactly when each row
increases only finitely often.
\end{proof}

\subparagraph*{Certificates and $k$-marked maps.}
For a prefix-independent objective $V$, a \emph{certificate for $V$} is a well-ordered set $P$ with a comparison $d_a(x,y)\in\{-1,0,+1\}$ for each label $a$ and pair of states $x,y$. A step is \emph{allowed} if its comparison is nonnegative and \emph{strict} if it is positive. We require two properties. Increasing the source or decreasing the target of an allowed step, with a strict change in either endpoint, makes the step strict. Also, along a word outside $V$, if all sufficiently late steps are allowed, only finitely many steps are strict. In particular the strict edges of a certificate form a monotone, $V$-sound target.

The singleton with all comparisons zero is a certificate. A well-ordered sum of certificates keeps their comparisons within each summand. A step to an earlier summand is strict and a step to a later one is forbidden. Along an eventually allowed path the index eventually stabilizes, so stability follows from the certificate at the final index. We also use \emph{tagged} states $(x,r)\in P\times\N$ in state-first lexicographic order. Compare the underlying states first. If this gives zero, use the sign of $r-s$ for a step from $(x,r)$ to $(y,s)$. Both constructions inherit endpoint monotonicity at the first field that changes. For tagged states on a losing word the underlying comparisons are eventually zero along an eventually allowed path. The tags thereafter form a nonincreasing sequence of natural numbers and eventually stabilize.

In a \emph{$k$-marked} graph, each edge $e$ carries a set of marks $M(e)\subseteq\{j\in\N:j<k\}$. A \emph{map} assigns to each vertex $u$ a state $p(u)$ of a common certificate and a tag $r(u)\in\N$. For an edge $e:u\xrightarrow{a}v$, a strict underlying step always suffices. Otherwise the step must tie, its source tag must satisfy $r(u)<k$, and the tags must satisfy
\[
 r(v)<r(u) \qquad\text{or}\qquad \bigl(r(v)=r(u)\ \text{ and }\ r(u)\notin M(e)\bigr).
\]
Thus an edge in the tagged certificate is either strict or has comparison zero with the same absent mark at both endpoints. At arity $k=0$ every underlying step must be strict.

\subparagraph*{Downward-closed cuts.}
For a well-ordered, monotone, \(U\)-sound target \(P\), let \(\Cuts(P)\) be its downward closed subsets,
including the empty set, ordered by inclusion; write \({\downarrow}x=\{y\in P:y\le x\}\) for the principal cut below \(x\). This is a well-order.
For \(a\in C\) let
\[
 X\weakCut aY\ \Longleftrightarrow\
   \forall y\in Y\ \exists x\in X\ (x\xrightarrow a y),\qquad
 X\strongCut aY\ \Longleftrightarrow\
   \exists x\in X\ \forall y\in Y\ (x\xrightarrow a y).
\]
Assign sign \(+\) to a strong step, \(0\) to a weak nonstrong step and \(-\)
otherwise. The strong steps are weak. Enlarging the source of a weak step
strictly supplies one new element above all old witnesses. Shrinking its
target strictly to \(Y'\subsetneq Y\) leaves an element \(y\in Y\setminus Y'\) strictly above every \(y'\in Y'\) (by linearity and downward closure), so a witness reaching \(y\) reaches all of \(Y'\) by target-down monotonicity.
Both operations make the step strong.

\begin{lemma}[Splicing cut witnesses]\label{lem:cut-splice}
For prefix-independent \(U\), a run of weak cut steps with infinitely many
strong steps spells a word in \(U\).
\end{lemma}
\begin{proof}
At each strong step fix a witness in its (necessarily nonempty) source cut that reaches the entire target cut.
Work backwards from the next fixed witness through the intervening weak
steps to an element of the target cut, then connect the previous fixed witness to that finite trace.
The resulting suffix is a path of \(P\), so prefix independence gives membership of the whole word in \(U\).
\end{proof}

\subsection{Lists with Strictly Decreasing Cuts}

Fix \(U\subseteq V\), both prefix-independent, a \(U\)-target \(P\), and a
sequence of \(V\)-certificates \(A_q\). Consider all finite lists with a
real entry \((X_q,z_q)\in\Cuts(P)\times A_q\) at each occupied depth \(q\).
Within each list require \(X_q\supsetneq X_{q+1}\). Read all positions after
the list as a symbol \(\top\) greater than every real entry. Use
lexicographic order, comparing the cut first within each entry.

For a labelled step, scan the entries in increasing depth. At two real
entries first use the weak/strong cut comparison for the label, then on a tie compare the \(A_q\) entries. A
step from \(\top\) to real has sign \(+\), from real to \(\top\) has sign
\(-\), and from \(\top\) to \(\top\) has sign \(0\). The first nonzero
comparison decides the list step. If none occurs, its sign is zero.

\begin{lemma}[Stability of lists with decreasing cuts]\label{lem:nested-lists}
The lists form a \(V\)-certificate.
\end{lemma}
\begin{proof}
In an infinite strictly descending sequence of lists, the first entry
eventually stabilizes because each slot order is a well-order. It cannot
stabilize at \(\top\), since then the remaining suffix is fixed. On the
tail where this entry is fixed, the next entry likewise stabilizes at a
real value. Repeating gives infinitely many fixed cuts, strictly decreasing
by the list condition, which is impossible. The lexicographic order is
therefore a well-order. For an endpoint improvement, an earlier strict
step persists, or the first improved slot was allowed and becomes strict.
This also handles the terminal symbol.

Consider an eventually allowed run on a word outside \(V\). Each fixed
slot eventually ties. To see this, the product of cut and \(A_q\)
comparisons at a real slot is a certificate by Lemma~\ref{lem:cut-splice} and the
stability of \(A_q\). Indeed, the cut steps are eventually weak, then
eventually tie, after which the \(A_q\) steps are eventually allowed and tie.
Padding preserves stability, since an allowed run can leave \(\top\) for
real at most once. Induct on the slot index. Once all earlier slots tie,
the next slot has to be allowed, hence eventually ties.

Suppose no finite \(B\) bounds the list lengths infinitely often; equivalently, the list lengths tend to infinity. At each fixed depth \(q\), eventually every list has length exceeding \(q\), so the depth-\(q\) cuts exist and their transitions are weak. Choose
strictly increasing times \(n_q\) such that depth \(q\) has this property
from \(n_q\) onwards. Follow depth \(q\) on
\([n_q,n_{q+1})\), switching on the final edge of the interval to the
depth \(q+1\) cut at time \(n_{q+1}\). The same-depth step was weak.
The new target is strictly smaller, so this switching step is strong.
We obtain a single weak cut run from time \(n_0\) onwards with infinitely many strong steps.
Lemma~\ref{lem:cut-splice} and prefix independence put the word in \(U\), a contradiction.

Consequently, some \(B\) bounds the list lengths infinitely often. On a
tail all slots with indices \(q<B\) tie. Working backwards from any later
list of length at most \(B\), slot \(B\) has target \(\top\). An allowed
scan with the preceding slots tied forces its source to be \(\top\) as
well. All deeper slots then tie. Arbitrarily late such lists show that all
sufficiently late list steps tie.
\end{proof}

\subsection{Gluing Height Slices}
Fix prefix-independent $U\subseteq V$ with $\TargetProperty(U)$. Let $K$ be a graph with a height $h:V(K)\to\N$ such that every path along which $h$ tends to infinity spells a word in $U$.

\begin{lemma}[Nested cuts at a vertex]\label{lem:height-cuts}
There are a well-ordered, monotone, $U$-sound target $P'$ and cuts $X_q(v)\in\Cuts(P')$, for every $q\le h(v)$, satisfying
\begin{align}
 X_q(v)&\supsetneq X_{q+1}(v) &&(q<h(v)),\label{eq:height-nesting}\\
 X_q(v)&\weakCut a X_q(u) &&(v\xrightarrow a u,\ q\le\min\{h(v),h(u)\}).\label{eq:height-edge}
\end{align}
\end{lemma}
\begin{proof}
Use boundary vertices \((v,q)\) for \(q\le h(v)\). Whenever a nonempty
finite path \(p:v\leadsto u\) stays at heights at least \(q\), insert a
private labelled copy of \(p\) from \((v,q)\) to each \((u,t)\) with
\(q<t\le h(u)\). All internal copy vertices are fresh. Every infinite
path after its first boundary traverses infinitely many finite blocks
with strictly increasing floors. Its projection to \(K\) has \(h\to\infty\).
The block graph thus satisfies \(U\), also from an internal vertex, by
prefix independence. Fix a map to a \(U\)-target \(P\) and write
\(\gamma(v,q)\) for the boundary images.

Put \(P'=P\times\N\) in lexicographic order, with labelled edges ignoring
the second coordinate. This is again a \(U\)-target. Write
\(\alpha(v,q)=\max_{q\le t\le h(v)}\gamma(v,t)\) and set
\[
 B_q(v)=(\alpha(v,q),2(h(v)-q)),\qquad
 B_q^+(v)=(\alpha(v,q),2(h(v)-q)+1).
\]
The maximum ranges over finitely many levels and is nonincreasing in \(q\).
In particular \(B_{q+1}(v)<B_{q+1}^+(v)<B_q(v)\)
whenever \(q<h(v)\).

Call \(p:v\leadsto u\) eligible at \(q\) if it stays at heights at least
\(q\) and \(h(u)>q\). Let \(r_q(p)\) be the least state of \(P'\) from
which its label can be traced to end exactly at \(B_{q+1}^+(u)\). For nonempty \(p\)
the boundary copy ending at a floor attaining \(\alpha(u,q+1)\)
ensures a trace from \(B_q(v)\), using source monotonicity. For an empty
eligible path (which occurs only when \(q<h(v)\)), \(r_q(p)=B_{q+1}^+(v)<B_q(v)\); at \(q=h(v)\) only nonempty paths can be eligible. Thus all these least
sources exist and are bounded by \(B_q(v)\).

Let \(X_q(v)\) be the cut generated by those \(r_q(p)\) for eligible paths
from \(v\) (with \(X_q(v)=\emptyset\) if none exists). For \(q<h(v)\) the empty path gives \(B_{q+1}^+(v)\in X_q(v)\), whereas
\(X_{q+1}(v)\subseteq{\downarrow} B_{q+1}(v)\) and \(B_{q+1}(v)<B_{q+1}^+(v)\). This proves
\eqref{eq:height-nesting}. Under the hypotheses of \eqref{eq:height-edge}, prepend the
edge to any eligible \(p\) from \(u\). The resulting \(ep\) is eligible
from \(v\). Its least source has an \(a\)-edge to some state at least
\(r_q(p)\), and hence to every smaller element by monotonicity. This
proves \eqref{eq:height-edge} (vacuously when \(X_q(u)=\emptyset\)).
\end{proof}

Before gluing height slices, note how marks maintain earlier return requirements across the stages of Theorem~\ref{thm:union-targets}. Once component $j$ has been fixed at a floor $q_j$ and we enter the bad core of that slice, the remaining graph stays at heights $h_j \ge q_j$ and carries mark $j$ on edges landing at $h_j = q_j$. In the bad core, Lemma~\ref{lem:union-core} lets each subsequent round visit every old mark, so the path returns to each previously chosen floor infinitely often.

\begin{lemma}[Gluing height slices]\label{lem:height-slices}
Equip the graph \(K\) above with \(k\) edge marks. Let \(K_q\) keep all vertices of height
at least \(q\) and all edges between them. Add mark \(k\) to each edge of
\(K_q\) landing at height \(q\). If each \(K_q\) has a \((k+1)\)-marked
map for \(V\), then \(K\) has a \(k\)-marked map for \(V\).
\end{lemma}
\begin{proof}
Write \((z_q(v),s_q(v))\) for the state and tag of the slice map. Use the tagged slice certificate as \(A_q\) in Lemma~\ref{lem:nested-lists}. At
\(v\), retain the slots up to and including
\[
 \ell(v)=\min\bigl(\{h(v)\}\cup\{q\le h(v):s_q(v)<k\}\bigr),
\]
where \(s_q\) denotes the slice tag. The entry at depth \(q\) is \((X_q(v),(z_q(v),s_q(v)))\).
Use \(s_{\ell(v)}(v)\) as outer tag. Equation~\eqref{eq:height-nesting} makes
every resulting list legal.

For an edge \(v\to u\), all common slots are allowed by
\eqref{eq:height-edge} and the slice maps. A strict slot suffices. If all
common slots tie and \(\ell(v)<\ell(u)\), the next comparison is strict
from \(\top\) to real. Otherwise set \(m=\ell(u)\le\ell(v)\).
At slot \(m\), the tie in the tagged certificate \(A_m\) means that the underlying \(K_m\)-step ties and \(s_m(v)=s_m(u)\); by the \((k+1)\)-marked map condition on \(K_m\), this common tag is a mark \(j\le k\) absent on the edge in \(K_m\).
If \(j=k\), then \(s_m(u)=k\) forces \(h(u)=m\) by the definition of \(\ell(u)\), so the landing
edge in \(K_m\) carries mark \(k\), a contradiction. Hence \(j<k\), which gives \(s_m(v)<k\) and thus \(\ell(v)\le m\), forcing \(\ell(v)=m\). Both outer tags equal \(j\), and this old
mark is absent. This is exactly the required arity-\(k\) tie.
\end{proof}

\subsection{One Path Witnessing Failure of All Components}

Call a marked graph \emph{bad} if it has no map. Call a vertex $u$ \emph{good} if its reachable cone $G[u]$ has a map.

\begin{lemma}[Reachable marks in a bad core]\label{lem:union-core}
Removing all good vertices from a bad graph leaves a nonempty induced subgraph in which every reachable cone is bad. From each vertex there is a positive-length finite path that visits every mark.
\end{lemma}
\begin{proof}
The set $U$ of good vertices is forward closed by restriction. To map $G[U]$, well-order the good vertices and take the ordered sum of their cone certificates. At each vertex use the map from the first cone containing it. The chosen index cannot increase along an edge, since a cone containing its source contains its target. A decrease is strict, and at equal indices the cone map applies. All choices here, in Lemma~\ref{lem:height-slices}, and below are over sets (in ZFC one can first restrict to witnesses of least rank for each cone or slice).

If $G$ is bad, its \emph{bad core} $B=G[V(G)\setminus U]$ is nonempty and every cone $B[u]$ is bad. Indeed, a map on $B[u]$ would extend to $G[u]$ by putting the good vertices in a lower summand and using the map on $G[U]$ there. Forward closure ensures that every crossing edge goes down and that a path to a bad vertex stayed in $B$. The core has no sinks, since a cone with no edges admits the singleton map. From each vertex of the core every mark is reachable on some edge, since a mark absent throughout a cone would give a map to the singleton with that constant tag. Visiting one mark after another therefore gives a finite path traversing all $k$ marks. Take one edge when $k=0$ so the path always has positive length.
\end{proof}

\begin{proof}[Proof of Theorem~\ref{thm:union-targets}]
Let \(G\models V\). Unfold all finite paths from all its vertices into a
forest \(T\). The functions in Lemma~\ref{lem:component-height} give vertex heights
\(h_i\) on \(T\) using the labels from the relevant root. On any path
of \(T\), including one starting inside a tree, its word is in \(W_i\)
iff \(h_i\to\infty\), by prefix independence. Every subgraph retains this
property.

If \(T\) is bad at arity zero, start in a cone of its bad core. At stage \(i\), use Lemma~\ref{lem:union-core} to follow a positive-length finite walk visiting all old marks
in turn and restrict to the cone of its endpoint. Apply Lemma~\ref{lem:height-slices}
with \(h_i\) and \(U=W_i\). Some slice with its new floor mark is bad.
Every vertex of that slice's bad core lies in the current cone (which is rooted at the current vertex); walk within the current cone to a vertex in that slice's bad core and
restrict to its cone inside the new core. The walk to the new core respects all old constraints.
The new floor is imposed only after arrival. Repeat with \(i+1\).
For every \(i\) the infinite path eventually stays at heights \(h_i\ge q_i\)
and visits \(h_i=q_i\) infinitely often. Thus its word
belongs to none of the \(W_i\), contradicting \(G\models V\).

We have an arity-zero map on \(T\), hence a map to the target of its strict
steps. Assign each vertex of \(G\) the least image of its occurrences in
\(T\). Every outgoing edge lifts from the chosen occurrence, and lowering
its endpoint preserves the target edge. This maps \(G\) itself.
\end{proof}

%% file: sections/04-block-transfer.tex
\section{From Block Targets to Positional Strategies}\label{sec:block-transfer}

\begin{figure}[t]
  \centering
  \begin{tikzpicture}[
    >=Stealth,
    scale=0.82,
    transform shape,
    box/.style={
      rectangle, draw=black!75, rounded corners=3pt, fill=white,
      minimum width=2.55cm, text width=2.45cm, minimum height=0.80cm,
      align=center, inner sep=2.8pt, font=\footnotesize
    },
    hi/.style={box, fill=black!7, thick},
    albl/.style={font=\scriptsize, align=center}
  ]
    \node[font=\footnotesize\bfseries, anchor=west] at (-1.35, 3.12)
      {(a) Closure pipeline for Theorem~\ref{thm:main}};

    \node[box] (A) at (0.00, 2.34) {Components $W_i \in \bPi{3}$\\[-1pt]{\scriptsize positional over $C$}};
    \node[box] (B) at (4.55, 2.34) {$\TargetProperty(W_i^{\mathrm{bl}})$\\[-1pt]{\scriptsize targets on $D$}};
    \node[box] (C) at (9.10, 2.34) {$\TargetProperty(V^{\mathrm{bl}})$\\[-1pt]{\scriptsize $V = \bigcup_i W_i$}};
    \node[hi]  (D) at (13.65, 2.34) {$V$ positional\\[-1pt]{\scriptsize uniform over $C$}};

    \draw[->, thick] (A) -- node[albl, above=1pt] {Lem.~\ref{lem:block-selector}}
                            node[albl, below=1pt] {selector game} (B);
    \draw[->, thick] (B) -- node[albl, above=1pt] {Thm.~\ref{thm:union-targets}}
                            node[albl, below=1pt] {height fusion} (C);
    \draw[->, thick] (C) -- node[albl, above=1pt] {Thm.~\ref{thm:block-transfer}}
                            node[albl, below=1pt] {block transfer} (D);

    \draw[draw=black!50, dashed, rounded corners=5pt, fill=black!2]
      (-1.45, -1.25) rectangle (15.10, 1.16);
    \node[font=\footnotesize\bfseries, anchor=west] at (-1.28, 0.88)
      {(b) Inside Theorem~\ref{thm:block-transfer}: reducing Eve's moves on $R = \Vwin(A,V)$};

    \draw[->, dashed, black!60, thick] (11.375, 1.78) -- (11.375, 1.16);

    \node[box] (R1) at (0.00, 0.04) {Arena on $R$\\[-1pt]{\scriptsize arbitrary degree}};
    \node[box] (R2) at (4.55, 0.04) {$\le 2$ Eve moves\\[-1pt]{\scriptsize per vertex of $R$}};
    \node[box] (R3) at (9.10, 0.04) {Strategy $\tau$\\[-1pt]{\scriptsize $+\le 1$ losing loop}};
    \node[hi]  (R4) at (13.65, 0.04) {$\tau$ wins on $R$\\[-1pt]{\scriptsize uniform over $C$}};

    \draw[->, thick] (R1) -- node[albl, above=1pt] {Lem.~\ref{lem:two-choices}}
                             node[albl, below=1pt] {2-copy cover} (R2);
    \draw[->, thick] (R2) -- node[albl, above=1pt] {Lem.~\ref{lem:thin-restriction}}
                             node[albl, below=1pt] {5-colouring} (R3);
    \draw[->, thick] (R3) -- node[albl, above=1pt] {Lem.~\ref{lem:chain-test}}
                             node[albl, below=1pt] {chain\\[-1.5pt]hypothesis} (R4);

    \draw[decorate, decoration={brace, amplitude=4pt, mirror}, black!65]
      (1.65, -0.68) -- (7.45, -0.68)
      node[midway, below=3pt, albl] {both apply separated restarts (Lem.~\ref{lem:separated-choices}, block lengths $\ge 2$)};
  \end{tikzpicture}
  \caption{Architecture of the proof of Theorem~\ref{thm:main}. (a) Ordinary positionality of each component yields block targets over $D = \bigcup_{k\ge 2} C^k$ (Lemma~\ref{lem:block-selector}), which fuse under countable unions (Theorem~\ref{thm:union-targets}) and transfer back to single moves (Theorem~\ref{thm:block-transfer}). On an Eve-only chain, a winning play satisfies some $W_i$, so positionality of that component supplies the chain hypothesis of Theorem~\ref{thm:block-transfer}. (b) Within Theorem~\ref{thm:block-transfer}, separated restarts eliminate arbitrary branching via a two-copy cover and a five-colouring, leaving at most one losing self-loop per vertex to be ruled out on a one-player chain.}
  \label{fig:proof-architecture}
\end{figure}
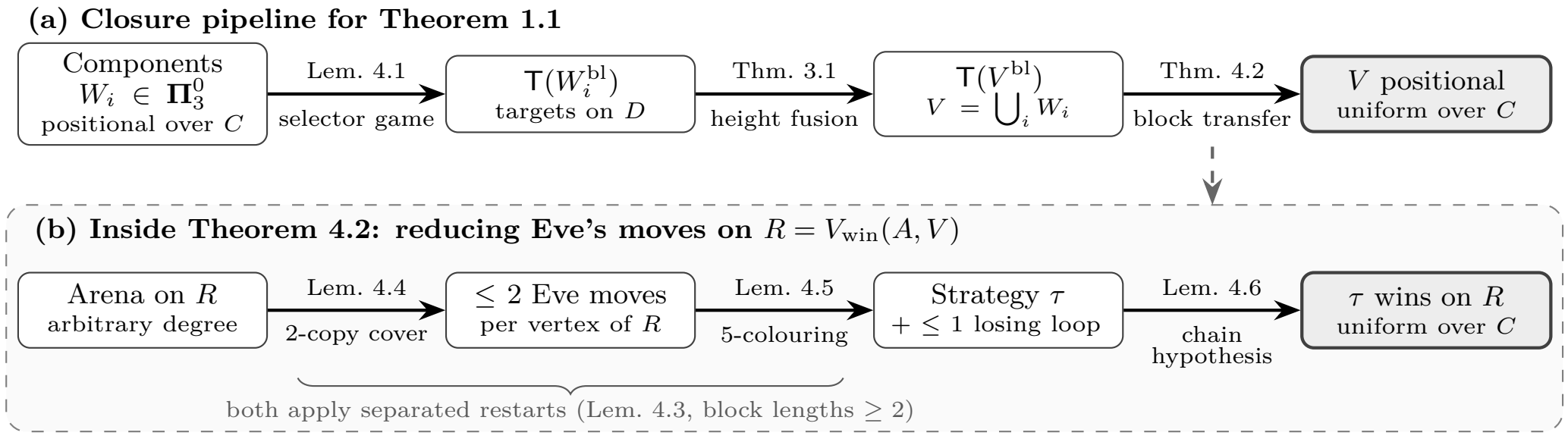

To apply Theorem~\ref{thm:union-targets} without a neutral-letter assumption, we pass to an alphabet of blocks of length at least two and then transfer the resulting union target back to single moves in the original arena (Figure~\ref{fig:proof-architecture}). Let $D=\bigcup_{k\ge2}C^k$, with the discrete topology. For $U\subseteq C^\omega$, let $U^{\mathrm{bl}}\subseteq D^\omega$ consist of the block sequences whose concatenation is in $U$. Concatenation is continuous, since a finite prefix of the output is determined by finitely many input blocks. It also preserves prefix independence under preimages. In particular,
\[
  \left(\bigcup_i W_i\right)^{\mathrm{bl}}=\bigcup_i W_i^{\mathrm{bl}},
  \qquad W_i\in\bPi{3}\ \Longrightarrow\ W_i^{\mathrm{bl}}\in\bPi{3}.
\]

\subsection{An Ordered Target from a Game on Real Letters}

\begin{lemma}[Block targets from ordinary positionality]\label{lem:block-selector}
For every prefix-independent \(U\) positional on all arenas over \(C\),
\(\TargetProperty(U^{\mathrm{bl}})\) holds.
\end{lemma}
\begin{proof}
If \(U=\emptyset\), rank any graph without infinite paths by ordinals,
with all edges strictly decreasing. Otherwise take \(H\models U^{\mathrm{bl}}\).
At each sink attach a private infinite chain spelling a block sequence
in \(U^{\mathrm{bl}}\). Prefix independence preserves soundness. Thus assume
there are no sinks.

Split each \(v\) into states \(s=(v,c)\) for all letters \(c\) occurring
first in a block on an outgoing edge. Write \(S\) for the set of these
states. For every edge \(v\xrightarrow{cu}v'\) of \(H\), where \(u\ne\epsilon\),
put \((v,c)\xrightarrow{cu}(v',c')\) for every copy of \(v'\).

Make a selector game over the original alphabet \(C\), adapting Ohlmann's subset-choice game~\cite{Ohlmann2023UniversalGraphs} by using each block's first letter and nonempty suffix to implement the two players' choices without a neutral letter. At a nonempty subset
\(X\subseteq S\), Eve chooses any \(s=(v,c)\in X\), emitting \(c\).
At \(s\), Adam chooses a split edge \(s\xrightarrow{cu}t\) and a
nonempty subset \(Y\ni t\). His move spells the nonempty \(u\) on a
private forced chain (a dedicated edge when \(|u|=1\)) ending at \(Y\),
so the chosen split edge and target \(t\) are recorded in the history.
From every subset Eve can win by choosing the
previously announced \(t\) whenever there is one. This follows a path
in \(H\). Pointwise positionality gives uniform positionality by Section~\ref{sec:prelim}. Fix a winning positional selector \(\sigma(X)\).
Well-order \(S\) by repeatedly removing \(\sigma(X)\) from the remaining
set \(X\) by transfinite recursion. For each \(s\), its removal set \(Y_s\)
contains all \(t\ge s\) and \(\sigma(Y_s)=s\).

Close the split graph under increasing sources and decreasing targets
in this well-order. An infinite path in its closure has supporting
original edges \(p_n\xrightarrow{c_n u_n}t_n\). If \(x_n\) is the state at position \(n\) on the path, then \(p_n\le x_n\) and \(x_{n+1}\le t_n\), hence \(p_{n+1}\le t_n\). In the selector game start at \(Y_{p_0}\). After the
edge from \(p_n\), Adam can announce \(Y_{p_{n+1}}\ni t_n\), so Eve's
selector picks the required next state. Thus the concatenated word is in
\(U\). The closure is a \(U^{\mathrm{bl}}\)-target \(P\).

Map the original \(v\) to the cut generated in \(P\) by all copies
\((v,c)\). For \(v\xrightarrow{cu}v'\), the single copy \((v,c)\)
reaches every copy of \(v'\), hence its whole cut. Every original edge
maps to a strong cut step. By Lemma~\ref{lem:cut-splice}, these strong
cut steps form a \(U^{\mathrm{bl}}\)-target.
\end{proof}

\subsection{Returning to the Original Arena}

\begin{theorem}[From block targets to single moves]\label{thm:block-transfer}
Let $V\subseteq C^\omega$ be prefix-independent. Suppose every graph satisfying $V^{\mathrm{bl}}$ maps to a well-ordered, target-down monotone, $V^{\mathrm{bl}}$-sound target. Suppose also that on every Eve-owned chain $0\to1\to2\to\cdots$, with at most one additional self-loop per vertex and each such loop labelled $b$ with $b^\omega\notin V$, a win for $V$ from $0$ implies a positional win from $0$. Then $V$ is uniformly positional on every set-sized arena over $C$.
\end{theorem}

In Lemmas~\ref{lem:separated-choices}--\ref{lem:thin-restriction} we assume the block-target hypothesis of Theorem~\ref{thm:block-transfer}. It lets us fix choices at vertices separated by at least two moves. We use the chain hypothesis in Lemma~\ref{lem:chain-test}, once Eve's remaining alternatives are self-loops.

\begin{lemma}[Fixing choices at separated vertices]\label{lem:separated-choices}
Let \(S\) be a set of Eve vertices with no edge from \(S\) to \(S\).
One can fix one move at every winning vertex of \(S\) simultaneously and
preserve the winning region. This uses only the block-target hypothesis.
\end{lemma}
\begin{proof}
Choose a winning strategy from each winning start and form their disjoint
forest \(T\) of consistent histories. Every infinite branch starting at
any node of \(T\) has its word in \(V\), since it extends a winning
history and \(V\) is prefix-independent. From \(T\) form a graph on the
same nodes with a block edge for each path in \(T\) of length at least
two. Every infinite block path concatenates to a branch, so there is a
map \(\beta:T\to P\) into a sound block target. For every such path,
\begin{equation}\label{eq:block-forest}
   t\overset{d}{\leadsto}t' \quad\Longrightarrow\quad
                 \beta(t)\xrightarrow{d}_P\beta(t').
\end{equation}
For each winning \(x\in S\), choose a history \(t_x\) over \(x\) with
least image \(m(x)=\beta(t_x)\) among all occurrences of \(x\), and fix its prescribed edge at \(x\).
From any winning start follow its tree until the first visit to \(S\).
At each visit to \(x\in S\) restart at \(t_x\), then follow that tree
until the next visit. All reached vertices are winning by prefix
independence. This defines a history-dependent strategy using the fixed
edges. With finitely many restarts its tail lies in a winning tree.

With infinitely many restarts, let \(x_j,x_{j+1}\) be consecutive restart
vertices, \(u_j\) the actual landing history before the next restart, and
\(d_j\) the intervening word. Separation gives \(|d_j|\ge2\), so \(d_j\in D\). Within one
tree, \eqref{eq:block-forest} gives \(m(x_j)\xrightarrow{d_j}_P\beta(u_j)\). Since \(u_j\)
lies over \(x_{j+1}\), \(m(x_{j+1})\le\beta(u_j)\). Downward closure gives
\[
                       m(x_j)\xrightarrow{d_j}_P m(x_{j+1}).
\]
These very edges form one infinite path in \(P\). Its concatenation is the
suffix from the first restart and belongs to \(V\). Restricting Eve's moves
can only shrink her region, so the two regions agree.
\end{proof}

\begin{lemma}[Two choices per vertex]\label{lem:two-choices}
One can retain at most two outgoing edges at each winning Eve vertex and
preserve the winning region.
\end{lemma}
\begin{proof}
Make two copies \((x,0),(x,1)\) of every vertex, with the same owner. An
edge \(e:x\xrightarrow{a}y\) lifts from \((x,b)\) to \((y,1-b)\) with
the same label. From either initial bit, histories and plays project
bijectively to those in the original arena, preserving ownership and
labels. Thus both copies of each winning vertex are winning.

Apply Lemma~\ref{lem:separated-choices} to the winning Eve vertices with bit zero. Apply
it again in the resulting arena to those with bit one. Each set is
separated even when an original edge is a self-loop. Previously fixed
moves are still the only moves at their sources. Both choices are now
fixed throughout the lifted winning region. Every compatible play from
there wins, since the region stays winning with just those Eve moves.

In the original arena start with bit zero, toggle it on every edge and
play the projected move for the current copy. Each resulting play lifts
to a winning one. At each winning \(x\) this strategy uses only the two
projected edges. Retain them both. The bit-dependent strategy is still
available in the restriction, so every originally winning vertex still
wins there.
\end{proof}

For example, take one Eve vertex with loops \(a,b\) and the objective
``infinitely many \(a\)'s''. Playing \(a\) at bit zero and \(b\) at bit
one wins. Keeping just the \(b\) edge would lose. The next two lemmas
justify the final choice from the retained edges.

\begin{lemma}[Restricting the moves]\label{lem:thin-restriction}
On the winning region one can restrict Eve's choices, preserving every
win, and prescribe one move at each Eve vertex so that each vertex has at
most one alternative. Every alternative is a self-loop whose constant word
loses for Eve.
\end{lemma}
\begin{proof}
Work inside \(R=\Vwin(A,V)\). All Adam edges from \(R\) stay in \(R\),
and every consistent history of a winning strategy stays there. Thus this
induced arena is sinkless and each of its vertices wins. Apply
Lemma~\ref{lem:two-choices}. Now fix every vertex at which Eve has a self-loop
\(a\) with \(a^\omega\in V\) to one such loop. From any start follow a
winning strategy until it reaches a fixed loop, then stay there. Prefix
independence preserves the win.

Let \(B\) consist of the remaining Eve vertices with two non-loop edges.
They have no self-loop, since at most two edges were retained. Form the
simple undirected graph on \(B\) joining distinct vertices whenever a
retained edge connects them in either direction. Every finite induced subgraph
on \(n>0\) vertices has at most \(2n\) edges, counted at their original
sources. Its average degree is at most four, so one vertex has degree at
most four. Repeated removal and greedy colouring in reverse order give a
five-colouring of every finite induced subgraph. For the whole graph,
in the compact space \(\{1,\ldots,5\}^{B}\) impose the closed condition
\(f(x)\ne f(y)\) for each edge. Each finite set of conditions holds in
some colouring by the finite argument. Compactness gives a proper colouring.
This is also the case \(k=2\) of de Bruijn and Erd\H{o}s's Theorem~3
\cite{deBruijnErdos1951}.

Apply Lemma~\ref{lem:separated-choices} to the five colour classes in order. At each
stage use a new winning forest in the currently restricted arena. Later
classes remain separated and every vertex of \(R\) remains winning.
Denote the resulting arena by \(A'\).

At every Eve vertex of \(A'\), choose a prescribed edge as follows. Keep
previously fixed moves. Else take the unique non-loop edge if it exists,
or any loop if all moves are loops. This defines a positional strategy
\(\tau\). Every alternative to \(\tau\) at an Eve vertex is now a self-loop
of some label \(b\) with \(b^\omega\notin V\). There is at most one
alternative.
\end{proof}

\begin{lemma}[Testing one play at a time]\label{lem:chain-test}
Let \(A'\) be any arena and \(\tau\) a positional strategy. Suppose that
at each Eve vertex the only possible alternative to \(\tau\) is a single
self-loop labelled \(b\) with \(b^\omega\notin V\). Under the one-player
chain hypothesis, \(\tau\) wins from every vertex of \(\Vwin(A',V)\).
\end{lemma}
\begin{proof}
Fix any \(\tau\)-play \(\pi=x_0e_0x_1e_1\cdots\) from a winning vertex.
Make a fresh Eve-only
chain on \(\N\). At level \(n\) put a forward edge labelled by
\(\operatorname{lbl}(e_n)\). If \(x_n\) is an Eve vertex with an
alternative edge, add its self-loop with its actual label at level
\(n\). Project level \(n\) to \(x_n\), the forward edge to \(e_n\), and an
added loop to its original edge. Repeated occurrences of one vertex use
distinct levels. An original self-loop chosen by \(\tau\) is represented
by a forward edge between these levels.

To see that level zero wins, take a winning strategy from \(x_0\) in
\(A'\). At a level projecting to Adam, take the forward edge. At a level
projecting to Eve, lift the move recommended on the projected history.
Every available Eve move of \(A'\) is represented at that level. The
result is an infinite chain path projecting edge by edge to a play of
the winning strategy, so the chain has a winning path. By the one-player
chain hypothesis it has a winning positional strategy from zero. If this
strategy ever took an added loop at a reached level, its play would stay
there forever and have a losing constant suffix. Hence it takes every
forward edge, and its word is exactly \(\operatorname{lbl}(\pi)\). This
proves the claim for every \(\tau\)-play from a winning vertex.
\end{proof}

\begin{proof}[Proof of Theorem~\ref{thm:block-transfer}]
Apply Lemma~\ref{lem:thin-restriction} on \(R=\Vwin(A,V)\), then
Lemma~\ref{lem:chain-test} to the prescribed choices in the resulting arena.
Every vertex of \(R\) wins in that arena, so the same \(\tau\) wins from
all of \(R\). Extend it arbitrarily outside \(R\). Since all of Adam's
edges from \(R\) were retained, every play of this extension from \(R\)
is a play considered in Lemma~\ref{lem:chain-test}.
\end{proof}

\begin{proof}[Proof of Theorem~\ref{thm:main}]
Lemma~\ref{lem:block-selector} gives $\TargetProperty(W_i^{\mathrm{bl}})$ for every $i$. These objectives are prefix-independent and $\bPi{3}$ over $D$. By Theorem~\ref{thm:union-targets}, their union $V^{\mathrm{bl}}$ satisfies $\TargetProperty(V^{\mathrm{bl}})$. To verify the chain hypothesis of Theorem~\ref{thm:block-transfer}, take a winning play in the Eve-owned chain. Its word belongs to some $W_i$. Eve can reproduce that play, so by positionality of $W_i$ she has a positional strategy winning for $W_i$ from $0$. The same strategy wins for $V$. Theorem~\ref{thm:block-transfer} now gives uniform positionality in the original arena.
\end{proof}

\begin{corollary}[Games allowing silent edges]\label{cor:silent-union}
Adopt the convention that silent letters \(\varepsilon\) are erased and
that a play with only finitely many visible letters loses for Eve. Let
\((W_i)_{i\in\N}\) be prefix-independent \(\bPi{3}\) objectives,
each positional in games with silent edges. Their union is positional
in those games as well.
\end{corollary}
\begin{proof}
In \((C\cup\{\varepsilon\})^\omega\) the subspace \(D_\infty=\bigcap_N\bigcup_{n\ge N}\{w:w_n\ne\varepsilon\}\) of words
with infinitely many visible letters is \(\bPi{2}\), and indeed \(\bPi{3}\) since each \(\{w:w_n\ne\varepsilon\}\) is closed. On this
subspace erasure is continuous. The lift of \(W_i\) is therefore a
relative \(\bPi{3}\) set in \(D_\infty\), hence the intersection
of \(D_\infty\) with an ambient \(\bPi{3}\) set. Each lifted
objective is prefix-independent and \(\bPi{3}\) on the enlarged
alphabet. Its ordinary positionality is the hypothesis for silent-edge
games. Apply Theorem~\ref{thm:main} there. Lifting commutes with union.
\end{proof}

%% file: sections/03-borel.tex
\section{\texorpdfstring{$\mathbf{\Sigma}^0_4$}{Sigma04}-Completeness over Finite and Countable Alphabets}
\label{sec:borel}

We now turn to the countable integer-score objectives $\Wexists$ of Corollary~\ref{cor:score-disjunction} and establish a sharp $\bSigma{4}$ upper bound for this family: every instance over any discrete alphabet belongs to $\bSigma{4}$, a three-letter quadratic instance over $\Cthree = \{a, b, c\}$ is already $\bSigma{4}$-complete, and three letters are minimal within the family (every instance on at most two letters collapses to $\bPi{3}$).
We also record a countable-alphabet variant using only unit updates in $\{-1, 0, 1\}$.

\subsection{Integer-Score Objectives, Borel Upper Bound, and the Matrix Set}

For a countable family of integer weights $w : \N \to C \to \Z$, a coordinate $i \in \N$, and $a \in C^\omega$, define the partial sums
\[
  S_i^a(0) = 0, \qquad S_i^a(n + 1) = S_i^a(n) + w_i(a_n).
\]
For a finite word $u = c_0 \cdots c_{m-1} \in C^*$, write $\wt_i(u) = \sum_{t < m} w_i(c_t)$, and for a finite path $p$ in a $C$-labelled graph write $\wt_i(p) = \wt_i(\lbl(p))$.
We write $S_i^a(n) \to +\infty$ if for every $m \in \N$ there exists $N \in \N$ such that $S_i^a(n) \ge m$ for all $n \ge N$, and define
\[
  \Wexists \;=\; \bigl\{ a \in C^\omega \;\bigm|\; \exists i \in \N,\; S_i^a(n) \to +\infty \bigr\}.
\]
Prepending a finite word $u \in C^*$ shifts $S_i^{ua}(|u| + n) = \wt_i(u) + S_i^a(n)$ for all $i, n \in \N$, so $\Wexists$ is prefix-independent.

Let $C$ be a discrete topological space and equip $C^\omega$ with the product topology (generated by prefix cylinders).
In any topological space $X$, recall the low levels of the Borel hierarchy~\cite{Kechris1995}: $\bPi{1}$ is the class of closed sets, $\bSigma{2}$ consists of countable unions of $\bPi{1}$ sets, $\bPi{3}$ consists of countable intersections of $\bSigma{2}$ sets, and $\bSigma{4}$ consists of countable unions of $\bPi{3}$ sets.
A subset $S \subseteq X$ is \emph{$\bSigma{4}$-complete} if $S \in \bSigma{4}$ and every $\bSigma{4}$ subset $D$ of Baire space $\N^\N$ admits a continuous reduction $f : \N^\N \to X$ with $f^{-1}(S) = D$.
On any product space $Z^I$ with discrete $Z$, a map $g : Z^I \to Y$ into a discrete space $Y$ is continuous whenever for every $x \in Z^I$ there is a finite set $F \subseteq I$ such that $g(x') = g(x)$ for all $x'$ agreeing with $x$ on $F$.

\begin{proposition}[$\bSigma{4}$ upper bound]
\label{prop:sigma04-upper}
For every discrete alphabet $C$ and every countable weight family $w : \N \to C \to \Z$, the set $\Wexists \subseteq C^\omega$ belongs to $\bSigma{4}$.
\end{proposition}

\begin{proof}
By definition,
\[
  \Wexists
  \;=\;
  \bigcup_{i \in \N} \bigcap_{B \in \N} \bigcup_{N \in \N} \bigcap_{n \ge N}
    \bigl\{ a \in C^\omega \;\bigm|\; S_i^a(n) \ge B \bigr\}.
\]
For fixed $i, n \in \N$, the partial sum $a \mapsto S_i^a(n)$ depends only on the first $n$ coordinates of $a$, hence is continuous into discrete $\Z$.
Each inner set $\{a \in C^\omega \mid S_i^a(n) \ge B\}$ is therefore closed (in fact clopen), so the intersection over $n \ge N$ is $\bPi{1}$.
Taking the union over $N$, the intersection over $B$, and the union over $i$ places $\Wexists$ in $\bSigma{4}$.
\end{proof}

To prove $\bSigma{4}$-hardness, we pass through the matrix divergence set
\[
  M \;=\; \bigl\{ x \in \N^{\N \times \N} \;\bigm|\; \exists i \in \N,\; \lim_{n \to \infty} x(i, n) = +\infty \bigr\},
\]
where $\N^{\N \times \N}$ carries the product of the discrete topology on $\N$.

\begin{lemma}[Completeness of the matrix divergence set]
\label{lem:matrix-complete}
The set $M \subseteq \N^{\N \times \N}$ is $\bSigma{4}$-complete.
\end{lemma}

\begin{proof}
As in Proposition~\ref{prop:sigma04-upper}, $M = \bigcup_{i \in \N} \bigcap_{B \in \N} \bigcup_{N \in \N} \bigcap_{n \ge N} \{x \mid x(i, n) \ge B\}$ belongs to $\bSigma{4}$.
For hardness, let $D = \bigcup_{i \in \N} U_i \subseteq \N^\N$ be any $\bSigma{4}$ set, with each $U_i \in \bPi{3}(\N^\N)$.
Applying Lemma~\ref{lem:component-height} (over the discrete alphabet $C = \N$) to each $U_i$ gives $h_i : \N^* \to \N$ with $x \in U_i \iff h_i(x{\upharpoonright}n) \to \infty$.
Define $F : \N^\N \to \N^{\N \times \N}$ by
\[
  F(x)(i, n) \;=\; h_i(x{\upharpoonright}n).
\]
Each output coordinate $(i, n)$ depends only on the finite prefix $x{\upharpoonright}n$, so $F$ is continuous.
Row $i$ of $F(x)$ tends to $+\infty$ if and only if $x \in U_i$, and therefore $F^{-1}(M) = D$.
\end{proof}

\subsection{Three-Letter Finite Alphabet Completeness}

We now show that three letters already suffice for $\bSigma{4}$-completeness.
Take the three-letter discrete alphabet $\Cthree = \{a, b, c\}$ with weights indexed by $i \ge 1$:
\[
  w_i(a) = i^2, \qquad w_i(b) = -2i, \qquad w_i(c) = 1 \qquad (i \ge 1).
\]
(Equivalently, with $0$-indexed coordinates $j \in \N$, set $w_j(a) = (j + 1)^2$, $w_j(b) = -2(j + 1)$, $w_j(c) = 1$.)
For a finite word $u \in \Cthree^*$, let $\#_a(u), \#_b(u), \#_c(u)$ denote the counts of $a, b, c$ in $u$.
Then for every $j \ge 1$, the weight of $u$ at coordinate $j$ is the linear form
\[
  \wt_j(u) \;=\; j^2 \#_a(u) - 2j \#_b(u) + \#_c(u).
\]
At cumulative counts $(A, B, C) = (t,\, i t,\, i^2 t + x)$ with $i \ge 1$ and $t, x \in \N$, this evaluates to
\begin{equation}
  \label{eq:quadratic-identity}
  j^2 A - 2j B + C \;=\; t(i - j)^2 + x.
\end{equation}
Thus coordinate $j = i$ takes the exact value $x$, while every other coordinate $j \ne i$ takes a value at least $t + x$.

To move from cumulative counts $(A, B, C)$ to $(A + \Delta A, B + \Delta B, C + \Delta C)$ without intermediate dips, we place all positive-weight letters before all negative-weight letters, forming the block word $W(\Delta A, \Delta B, \Delta C) = a^{\Delta A} c^{\Delta C} b^{\Delta B} \in \Cthree^L$ of length $L = \Delta A + \Delta C + \Delta B$.

\begin{figure}[t]
  \centering
  \begin{tikzpicture}[>=Stealth, scale=0.88, transform shape, lbl/.style={font=\footnotesize}]
    \begin{scope}[xshift=0cm]
      \draw[->] (0.2,0.3) -- (5.1,0.3) node[lbl,right] {$j$};
      \draw[->] (0.4,0.15) -- (0.4,3.0) node[lbl,left] {$S_j$};

      \draw[thick,black!75,domain=0.8:4.6,samples=60] plot (\x, {0.75 + 0.56*(\x - 2.7)^2});

      \foreach \x/\lab in {1.0/{i{-}2}, 1.85/{i{-}1}, 2.7/{i}, 3.55/{i{+}1}, 4.4/{i{+}2}} {
        \pgfmathsetmacro{\y}{0.75 + 0.56*(\x - 2.7)^2}
        \fill (\x,\y) circle (1.7pt);
        \draw[dotted,black!50] (\x,0.3) -- (\x,\y);
        \node[lbl,below] at (\x,0.26) {$\lab$};
      }
      \draw[dashed,black!60] (0.4,0.75) -- (2.7,0.75);
      \node[lbl,left] at (0.36,0.75) {$x$};
      \draw[dashed,black!60] (0.4,1.155) -- (3.55,1.155);
      \node[lbl,left] at (0.36,1.20) {$t{+}x$};

      \node[font=\small\bfseries] at (2.7,-0.45) {(a) Endpoint values $S_j = t(i-j)^2 + x$};
    \end{scope}

    \begin{scope}[xshift=7.0cm]
      \draw[->] (0.2,0.3) -- (5.95,0.3) node[lbl,right] {prefix $k$};
      \draw[->] (0.4,0.15) -- (0.4,3.0) node[lbl,left] {$S_j$};

      \coordinate (P0) at (1.75,1.65);
      \coordinate (Pa) at (2.80,2.45);
      \coordinate (Pc) at (3.60,2.75);
      \coordinate (P1) at (5.05,1.15);

      \fill[black!6] (1.75,1.15) -- (P0) -- (Pa) -- (Pc) -- (P1) -- cycle;

      \draw[dotted,black!50] (1.75,0.3) -- (P0);
      \draw[dotted,black!50] (3.60,0.3) -- (Pc);
      \draw[dotted,black!50] (5.05,0.3) -- (P1);

      \draw[dashed,black!60,thick] (0.4,1.15) -- (5.20,1.15);
      \node[lbl,left] at (0.36,1.15) {$\min$};

      \draw[thick] (P0) -- node[lbl,above left=-1pt] {$a^{\Delta A}$} (Pa)
                   -- node[lbl,above=1pt] {$c^{\Delta C}$} (Pc)
                   -- node[lbl,above right=-1pt] {$b^{\Delta B}$} (P1);

      \fill (P0) circle (1.9pt) node[lbl,left=3pt] {$S_j(\ell_m)$};
      \fill (Pa) circle (1.3pt);
      \fill (Pc) circle (1.3pt);
      \fill (P1) circle (1.9pt) node[lbl,above right=1pt] {$S_j(\ell_{m+1})$};

      \node[lbl,below] at (1.75,0.26) {$0$};
      \node[lbl,below] at (3.60,0.26) {$\Delta A{+}\Delta C$};
      \node[lbl,below] at (5.05,0.26) {$L_m$};

      \node[lbl,align=center,fill=black!6,inner sep=1.5pt] at (3.25,1.60)
        {$S_j \ge \min$\\[-1pt]\scriptsize(zero error)};

      \node[font=\small\bfseries] at (3.2,-0.45) {(b) Unimodal block $a^{\Delta A} c^{\Delta C} b^{\Delta B}$};
    \end{scope}
  \end{tikzpicture}
  \caption{Three-letter quadratic reduction (Theorem~\ref{thm:three-letter-complete}). (a) At $(A,B,C) = (t, it, i^2 t + x)$, the quadratic identity pins coordinate $i$ to $x$ while lifting all $j \ne i$ to at least $t + x$. (b) Ordering each block as $a^{\Delta A} c^{\Delta C} b^{\Delta B}$ increases every coordinate $j \ge 1$ on $a^{\Delta A} c^{\Delta C}$ and decreases it on $b^{\Delta B}$, keeping every intermediate prefix at least $\min\{S_j(\ell_m), S_j(\ell_{m+1})\}$ with zero error.}
  \label{fig:three-letter}
\end{figure}
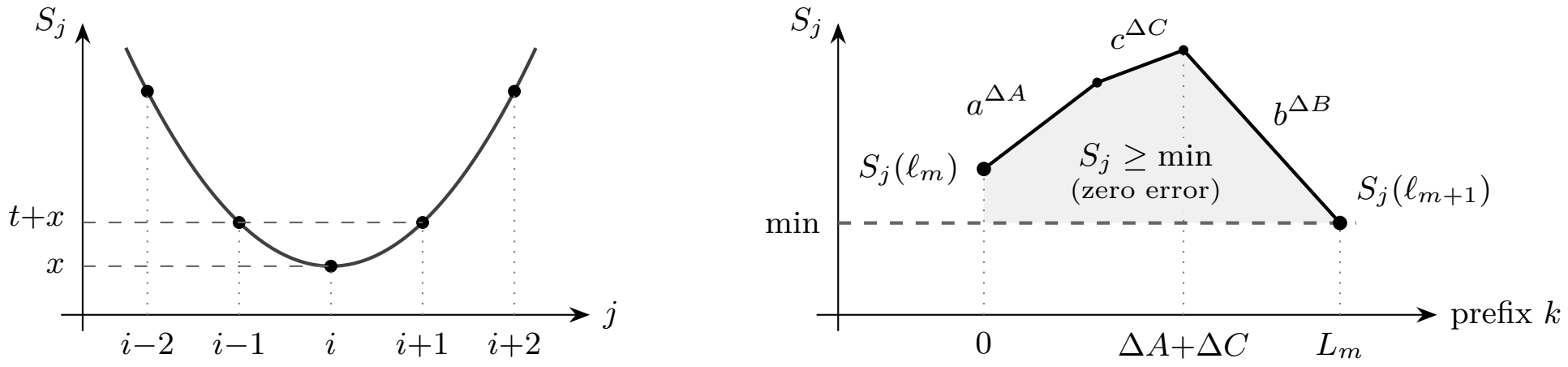

\Needspace{4\baselineskip}
\begin{lemma}[Unimodal block bound]
\label{lem:unimodal-block}
Let $A, B, C, \Delta A, \Delta B, \Delta C \in \N$ and put $W = a^{\Delta A} c^{\Delta C} b^{\Delta B}$.
For any $j \ge 1$, set $S_{\mathrm{start}} = j^2 A - 2j B + C$ and $S_{\mathrm{end}} = j^2(A + \Delta A) - 2j(B + \Delta B) + (C + \Delta C)$.
Then $\#_a(W) = \Delta A$, $\#_b(W) = \Delta B$, $\#_c(W) = \Delta C$, $|W| = \Delta A + \Delta C + \Delta B$, and every prefix $u$ of $W$ satisfies $S_{\mathrm{start}} + \wt_j(u) \ge \min\{S_{\mathrm{start}}, S_{\mathrm{end}}\}$.
\end{lemma}

\begin{proof}
The letter counts and length are immediate.
Fix a prefix $u$ of $W = a^{\Delta A} c^{\Delta C} b^{\Delta B}$ and recall $w_j(a) = j^2 > 0$, $w_j(c) = 1 > 0$, and $w_j(b) = -2j < 0$.
If $|u| \le \Delta A + \Delta C$, then $\#_b(u) = 0$, so $\wt_j(u) = j^2 \#_a(u) + \#_c(u) \ge 0$ and $S_{\mathrm{start}} + \wt_j(u) \ge S_{\mathrm{start}}$.
If $|u| > \Delta A + \Delta C$, then $\#_a(u) = \Delta A$, $\#_c(u) = \Delta C$, and $\#_b(u) \le \Delta B$, so $\wt_j(u) = j^2 \Delta A + \Delta C - 2j \#_b(u) \ge j^2 \Delta A + \Delta C - 2j \Delta B = S_{\mathrm{end}} - S_{\mathrm{start}}$, giving $S_{\mathrm{start}} + \wt_j(u) \ge S_{\mathrm{end}}$.
In both cases $S_{\mathrm{start}} + \wt_j(u) \ge \min\{S_{\mathrm{start}}, S_{\mathrm{end}}\}$.
\end{proof}

\begin{theorem}[Three-letter $\bSigma{4}$-completeness]
\label{thm:three-letter-complete}
Over the three-letter discrete alphabet $\Cthree = \{a, b, c\}$ with weights $w_i(a) = i^2$, $w_i(b) = -2i$, and $w_i(c) = 1$ ($i \ge 1$), the objective $\Wexists \subseteq \Cthree^\omega$ is $\bSigma{4}$-complete.
\end{theorem}

\begin{proof}
Membership $\Wexists \in \bSigma{4}$ is Proposition~\ref{prop:sigma04-upper}.
For hardness, by Lemma~\ref{lem:matrix-complete} (shifting row indices from $\N$ to $\N_+ = \{1, 2, \dots\}$), it suffices to construct a continuous map $\Phi_3 : \N^{\N_+ \times \N} \to \Cthree^\omega$ satisfying $\Phi_3^{-1}(\Wexists) = M_+$, where $M_+ = \{x : \N_+ \times \N \to \N \mid \exists j \ge 1,\, \lim_{n \to \infty} x(j, n) = +\infty\}$.

Fix the Cantor pairing bijection $\langle \cdot, \cdot \rangle : \N \times \N \to \N$ and let $(i_m, n_m) \in \N_+ \times \N$ be given by $(i_m - 1, n_m) = \langle \cdot, \cdot \rangle^{-1}(m)$.
Note that $i_m - 1 \le m$, $n_m \le m$, and $n \le \langle j - 1, n \rangle$ for all $j \ge 1$ and $n \in \N$.
Given $x \in \N^{\N_+ \times \N}$, define target cumulative counts $(A_m, B_m, C_m) \in \N^3$ recursively by $(A_0, B_0, C_0) = (0, 0, 0)$ and, for $m \ge 0$,
\begin{align*}
  t_m &\;=\; \max(A_m + 1,\, B_m,\, C_m,\, m + 1), \\
  (A_{m+1}, B_{m+1}, C_{m+1}) &\;=\; \bigl(t_m,\; i_m t_m,\; i_m^2 t_m + x(i_m, n_m)\bigr).
\end{align*}
Because $i_m \ge 1$, we have $\Delta A_m = A_{m+1} - A_m \ge 1$, $\Delta B_m = B_{m+1} - B_m \ge 0$, and $\Delta C_m = C_{m+1} - C_m \ge 0$, so $L_m = \Delta A_m + \Delta C_m + \Delta B_m \ge 1$.
Set $u_m(x) = a^{\Delta A_m} c^{\Delta C_m} b^{\Delta B_m} \in \Cthree^{L_m}$ and define $\Phi_3(x) = u_0(x) u_1(x) u_2(x) \cdots \in \Cthree^\omega$, with block boundaries $\ell_0 = 0$ and $\ell_{m+1} = \ell_m + L_m$.

Since $L_m \ge 1$ for every $m$, we have $\ell_m \ge m$.
Hence any position $s \in \N$ lies in some block $m \le s$, and $(A_k, B_k, C_k)$ for $k \le m + 1$ depends only on the finitely many entries $x(i_k, n_k)$ with $k \le s$.
Thus the $s$-th letter of $\Phi_3(x)$ depends only on finitely many coordinates of $x$, so $\Phi_3$ is continuous.

By induction on $m$ and Lemma~\ref{lem:unimodal-block}, at every block boundary $\ell_m$ the partial sum $S_j^{\Phi_3(x)}(\ell_m)$ equals $j^2 A_m - 2j B_m + C_m$.
By~\eqref{eq:quadratic-identity}, for every $m \ge 0$ and $j \ge 1$ (Figure~\ref{fig:three-letter}(a)):
\[
  S_j^{\Phi_3(x)}(\ell_{m+1}) \;=\; t_m(i_m - j)^2 + x(i_m, n_m)
  \;=\;
  \begin{cases}
    x(j, n_m) & \text{if } i_m = j, \\
    \ge t_m \ge m + 1 & \text{if } i_m \ne j.
  \end{cases}
\]
We verify that for every $j \ge 1$, $S_j^{\Phi_3(x)}(s) \to +\infty$ if and only if $x(j, n) \to +\infty$.

\emph{($\Rightarrow$)} Suppose $S_j^{\Phi_3(x)}(s) \to +\infty$, and fix $B \in \N$.
Choose $T \in \N$ such that $S_j^{\Phi_3(x)}(s) \ge B$ for all $s \ge T$.
For any $n \ge T$, put $m = \langle j - 1, n \rangle$.
Then $(i_m, n_m) = (j, n)$ and $\ell_{m+1} \ge m + 1 > n \ge T$, so $x(j, n) = S_j^{\Phi_3(x)}(\ell_{m+1}) \ge B$.

\emph{($\Leftarrow$)} Suppose $x(j, n) \to +\infty$, and fix $B \in \N$.
Choose $N \in \N$ such that $x(j, n) \ge B$ for all $n \ge N$, and put $M = \max(B,\, 2 + \max(\{0\} \cup \{\langle j - 1, n \rangle \mid n < N\})) \ge 2$.
For every $m \ge M$, write $m = m' + 1$: if $i_{m'} = j$ then $n_{m'} \ge N$ (otherwise $m' = \langle j - 1, n_{m'} \rangle \le M - 2 < m'$), so $S_j^{\Phi_3(x)}(\ell_m) = x(j, n_{m'}) \ge B$; if $i_{m'} \ne j$ then $S_j^{\Phi_3(x)}(\ell_m) \ge m' + 1 = m \ge B$.
Now take any position $s \ge \ell_M$, so $\ell_m \le s < \ell_{m+1}$ for some $m \ge M$.
Both endpoints $\ell_m$ and $\ell_{m+1}$ satisfy $S_j^{\Phi_3(x)} \ge B$, so Lemma~\ref{lem:unimodal-block} (Figure~\ref{fig:three-letter}(b)) directly gives $S_j^{\Phi_3(x)}(s) \ge \min\{S_j^{\Phi_3(x)}(\ell_m), S_j^{\Phi_3(x)}(\ell_{m+1})\} \ge B$.
Thus $S_j^{\Phi_3(x)}(s) \to +\infty$, proving $\Phi_3^{-1}(\Wexists) = M_+$.
\end{proof}

This reduction establishes the completeness assertion of Corollary~\ref{cor:score-disjunction}. Write $W_3$ for this fixed three-letter objective.

\subsection{Minimality of Three Letters and the Unit-Update Variant}

Within the family of weighted countable disjunctions $\Wexists$, three letters are already minimal for $\bSigma{4}$-completeness.

\begin{proposition}[Binary-alphabet collapse to $\bPi{3}$]
\label{prop:binary-pi03}
For every finite discrete alphabet $C$ with $|C| \le 2$ and every countable weight family $w : \N \to C \to \Z$, the objective $\Wexists \subseteq C^\omega$ belongs to $\bPi{3}$, and is therefore never $\bSigma{4}$-complete.
\end{proposition}

\begin{proof}
If $C = \emptyset$, then $C^\omega = \emptyset$ and $\Wexists = \emptyset \in \bPi{3}$.
Otherwise $|C| \in \{1, 2\}$, so we can pick $c_0, c_1 \in C$ with $C = \{c_0, c_1\}$.
The coordinatewise map $\varphi : C^\omega \to \{0, 1\}^\omega$ sending $c_1 \mapsto 1$ and any other letter to $0$ is continuous and pulls $\Wexists$ back from the binary weight family $w'_i(1) = w_i(c_1)$, $w'_i(0) = w_i(c_0)$.
Since $\bPi{3}$ is closed under continuous preimages, it suffices to prove the statement for $C = \{0, 1\}$.

For each $i \in \N$, set $\alpha_i = w_i(0)$ and $\beta_i = w_i(1) - w_i(0)$.
For $a \in \{0, 1\}^\omega$ and $n \in \N$, write $k_n(a) = \#\{t < n \mid a_t = 1\}$ and (for $n \ge 1$) $p_n(a) = k_n(a) / n$.
Then $S_i^a(n) = \alpha_i n + \beta_i k_n(a) = n(\alpha_i + \beta_i p_n(a))$.
Partition $\N = I_0 \sqcup I_+ \sqcup I_-$ according to $\beta_i = 0$, $\beta_i > 0$, or $\beta_i < 0$, and write $\Wexists = W_0 \cup W_+ \cup W_-$ accordingly, where $W_I = \{a \mid \exists i \in I,\, S_i^a(n) \to +\infty\}$.

On $I_0$ ($\beta_i = 0$), we have $S_i^a(n) = \alpha_i n$, so $W_0 = \{0, 1\}^\omega$ if some $i \in I_0$ has $\alpha_i > 0$ and $W_0 = \emptyset$ otherwise; in either case $W_0 \in \bPi{3}$.

On $I_+$ ($\beta_i > 0$), write $r_i = -\alpha_i / \beta_i \in \mathbb{Q}$, so $S_i^a(n) = \beta_i n(p_n(a) - r_i)$ and $S_i^a(n) \to +\infty \iff n(p_n(a) - r_i) \to +\infty$.
For any $i, j \in I_+$, the integer identity $\beta_i S_j^a(n) = \beta_j S_i^a(n) + (\alpha_j \beta_i - \alpha_i \beta_j) n$ holds, with $r_j \le r_i \iff \alpha_i \beta_j \le \alpha_j \beta_i$.
If $\{r_i \mid i \in I_+\}$ attains a minimum $r_{i_0}$, then $\beta_i S_{i_0}^a(n) \ge \beta_{i_0} S_i^a(n)$ for every $i \in I_+$, so $W_+ = \{a \mid S_{i_0}^a(n) \to +\infty\} \in \bPi{3}$.
Otherwise (including the degenerate case $I_+ = \emptyset$), every $i \in I_+$ admits $j \in I_+$ with $r_j < r_i$ (so $\alpha_j \beta_i - \alpha_i \beta_j \ge 1$).
We then claim $W_+ = \bigcup_{i \in I_+} \bigcup_{N \in \N} \bigcap_{n \ge N} \{a \in \{0, 1\}^\omega \mid S_i^a(n) \ge 0\}$ (equivalently, $\liminf_{n \to \infty} p_n(a) > \inf_{i \in I_+} r_i$).
Indeed, $S_i^a(n) \to +\infty$ clearly implies $S_i^a(n) \ge 0$ eventually; conversely, if $i \in I_+$ satisfies $S_i^a(n) \ge 0$ for all $n \ge N$, picking $j \in I_+$ with $\alpha_j \beta_i - \alpha_i \beta_j \ge 1$ gives $\beta_i S_j^a(n) \ge \beta_j S_i^a(n) + n \ge n$ for all $n \ge N$, whence $S_j^a(n) \to +\infty$ and $a \in W_+$.
Each inner intersection is closed ($\bPi{1}$), so $W_+ \in \bSigma{2} \subseteq \bPi{3}$.

On $I_-$ ($\beta_i < 0$), bitwise complement $a \mapsto (1 - a_t)_{t \in \N}$ is a homeomorphism of $\{0, 1\}^\omega$ swapping $w_i(0)$ and $w_i(1)$ and negating $\beta_i$, reducing $W_-$ to the positive-slope case and yielding $W_- \in \bPi{3}$.
Since $\bPi{3}$ is closed under finite unions, $\Wexists = W_0 \cup W_+ \cup W_- \in \bPi{3}$.
\end{proof}

\begin{remark}[General binary-alphabet objectives]
\label{rem:binary-alphabet}
Proposition~\ref{prop:binary-pi03} rules out $\bSigma{4}$-completeness for every objective of the form $\Wexists$ over $\{0, 1\}$.
Whether some \emph{other} objective over a strictly binary alphabet $\{0, 1\}$ is both positional and $\bSigma{4}$-complete remains open: although $\Cthree^\omega$ is homeomorphic to $\{0, 1\}^\omega$, topological block encodings expose intermediate vertices to Eve and Adam and need not preserve positionality.
\end{remark}

If instead weights are restricted to $\{-1, 0, 1\}$ at the cost of a countably infinite alphabet, $\bSigma{4}$-completeness is also attained directly.
Define the discrete \emph{unit-update alphabet} $\Cunit = \{0\} \cup \{+e_i, -e_i \mid i \in \N\}$ with weights $\wunit_j(0) = 0$, $\wunit_j(+e_i) = \mathbf{1}_{j=i}$, and $\wunit_j(-e_i) = -\mathbf{1}_{j=i}$.

\begin{proposition}[Unit-update $\bSigma{4}$-completeness]
\label{prop:unit-complete}
Over the countably infinite discrete alphabet $\Cunit$ with weights $\wunit$, the objective $\Wexists \subseteq \Cunit^\omega$ is $\bSigma{4}$-complete.
\end{proposition}

The reduction encodes each matrix $x \in \N^{\N \times \N}$ stage by stage using monotone blocks of $+e_i$ and $-e_i$ separated by the neutral letter $0$; the short proof appears in Appendix~\ref{app:omitted}.

%% file: sections/08-discussion.tex
\section{Finite-Arena Properties of \texorpdfstring{$\Wexists$}{W\_exists} and \texorpdfstring{$W_3$}{W3}}
\label{sec:finite-arenas}

On finite arenas, the integer-score disjunction $\Wexists$ and its complete three-letter instance $W_3$ exhibit a sharp asymmetry between the two players and a sharp finite coordinate cutoff.
Unlike Eve, Adam can require infinite memory even on tiny finite arenas; nevertheless, Eve's winning region on any finite arena is already determined by finitely many coordinates, with optimal threshold $2n - 1$ for $W_3$ on $n$-vertex arenas.

\subsection{Infinite Memory for Adam}

Proposition~\ref{prop:adam-infinite-memory} shows that even a single vertex with two coordinates forces Adam to use infinite memory.
Proposition~\ref{prop:three-letter-memory} establishes the same lower bound for the fixed $\bSigma{4}$-complete objective $W_3$ of Theorem~\ref{thm:three-letter-complete}, showing in particular that its $\bPi{4}$-complete complement is not positional.

\begin{proposition}[Adam's infinite-memory lower bound]
\label{prop:adam-infinite-memory}
Consider the one-vertex arena owned by Adam with two self-loops over $C = \{0, 1\}$ carrying weight vectors $(w_0(0), w_1(0)) = (2, -1)$ and $(w_0(1), w_1(1)) = (-1, 2)$, with objective $\Wexists^{(2)} = \{a \in C^\omega \mid S_0^a(n) \to +\infty \lor S_1^a(n) \to +\infty\}$.
Then Adam has an infinite-memory winning strategy, whereas Eve wins against every deterministic finite-memory strategy of Adam.
\end{proposition}

\begin{proof}
\emph{Winning infinite-memory play for Adam.}
Partition time into stages $m = 0, 1, 2, \dots$ of lengths $L_m = 3^m$, starting at $N_m = \sum_{k < m} 3^k = (3^m - 1)/2$.
During stage $m$, Adam repeats letter $1$ (weight $(-1, 2)$) if $m$ is even, and letter $0$ (weight $(2, -1)$) if $m$ is odd.
Since every letter adds at most $2$ to either coordinate, $S_0^a(N_m), S_1^a(N_m) \le 2 N_m$.
Hence at the end of every even stage $m$, $S_0^a(N_{m+1}) = S_0^a(N_m) - 3^m \le 2 N_m - 3^m = -1 < 0$, and symmetrically at the end of every odd stage $m$, $S_1^a(N_{m+1}) \le -1 < 0$.
Because $N_{m+1} \ge 3^m \to \infty$, both coordinates drop below $0$ infinitely often, so $a \notin \Wexists^{(2)}$ and Adam wins.

\emph{Failure of finite-memory strategies.}
Any deterministic finite-memory strategy for Adam visits a finite state set $Q$, so by pigeonhole the resulting play $a \in \{0, 1\}^\omega$ is ultimately periodic: $a_{n + p} = a_n$ for all $n \ge t_0$ for some $t_0 \in \N$ and $p \ge 1$.
Let $\Delta_i = \sum_{t = t_0}^{t_0 + p - 1} w_i(a_t)$ ($i \in \{0, 1\}$) be the net drift over one period.
Because $w_0(c) + w_1(c) = 1$ for both $c \in \{0, 1\}$, we have $\Delta_0 + \Delta_1 = p \ge 1$, so some $i \in \{0, 1\}$ satisfies $\Delta_i \ge 1$.
Since each step drops coordinate $i$ by at most $1$, writing $n \ge t_0$ as $n = t_0 + q p + r$ ($0 \le r < p$) gives $S_i^a(n) = S_i^a(t_0) + q \Delta_i + \sum_{t = t_0}^{t_0 + r - 1} w_i(a_t) \ge S_i^a(t_0) + q - p \to +\infty$, so $a \in \Wexists^{(2)}$ and Eve wins.
\end{proof}

\begin{proposition}[Opponent memory for the three-letter complete objective]
\label{prop:three-letter-memory}
There is a finite arena with one decision vertex from which Adam wins the complement of $W_3$, and every deterministic finite-memory strategy for Adam loses.
\end{proposition}
\begin{proof}
At the decision vertex Adam chooses one of two cycles, labelled $u=ab$ and $v=bccc$. Each remaining vertex has a single outgoing edge. The changes in coordinate $j\ge1$ on a return to the decision vertex are
\[
  \wt_j(u)=j^2-2j,\qquad \wt_j(v)=3-2j .
\]
Schedule each coordinate infinitely often. When coordinate $1$ is scheduled, repeat $u$ until its score is at most zero. When $j\ge2$ is scheduled, repeat $v$ until score $j$ is at most zero. Take at least one cycle in each stage. The chosen cycle has strictly negative weight in the scheduled coordinate, so every stage ends. Every score is at most zero at arbitrarily late returns, and Adam wins.

Under a finite-memory strategy, the memory state at successive returns determines the next cycle and the next memory state. The resulting cycle sequence is ultimately periodic. If its period contains $r>0$ copies of $u$ and $s$ copies of $v$, the period weight is
$rj^2-2(r+s)j+3s$, which is positive for some fixed sufficiently large $j$. If the period consists entirely of $v$, coordinate $1$ gains one per cycle. In either case, the positive gain per period forces the chosen score to tend to $+\infty$, since there are only finitely many offsets within a period.
\end{proof}

\subsection{Reducing the Number of Coordinates}
\label{sec:finite-coordinates}

Fix an arena $A$ with finitely many vertices and edges. Write $D_i=\{x\in C^\omega\mid S_i^x(t)\to+\infty\}$, so that $\Wexists=\bigcup_i D_i$.
Call two coordinates equivalent on $A$ if their weights have the same sign (negative, zero, or positive) on every simple directed cycle of $A$, including loops.
There are only finitely many such cycles, hence only finitely many equivalence classes.

\begin{proposition}[Coordinate reduction by cycle signs]
\label{prop:cycle-signs}
If a set $R$ of coordinates meets every equivalence class, then
\[
  \Vwin(A,\Wexists)=\Vwin\Bigl(A,\bigcup_{r\in R}D_r\Bigr).
\]
\end{proposition}
\begin{proof}
Fix $v\in\Vwin(A,\Wexists)$. By Corollary~\ref{cor:score-disjunction}, Eve has a positional strategy winning from $v$. Keep only its chosen edge at each Eve vertex.
Suppose the resulting graph admits a path $\pi$ from $v$ on which every coordinate in $R$ fails to tend to $+\infty$.
Let $H$ consist of the edges traversed infinitely often by $\pi$ and their endpoints. A tail of $\pi$ stays in $H$ and visits every edge of $H$ infinitely often, so $H$ is nonempty and strongly connected.

For each $r\in R$, either $H$ has a negative simple cycle in coordinate $r$, or all its simple cycles have weight zero in that coordinate.
To see this, suppose there is no negative simple cycle. Let $d(x)$ be the minimum $r$-weight of a path in $H$ from a fixed vertex to $x$.
The minimum is attained on a simple path, since erasing a simple cycle cannot increase the weight.
Each edge $e:x\to y$ of $H$ has nonnegative reduced weight $w_r(\lbl(e))+d(x)-d(y)$. A positive cycle would contain an edge of positive reduced weight.
That edge recurs infinitely often on $\pi$, and $d$ is bounded on $H$. Summing the reduced weights would give $S_r^{\lbl(\pi)}(t)\to+\infty$, a contradiction.

Every simple cycle of $H$ is also a simple cycle of $A$, so the same alternatives hold for every coordinate.
Follow $\pi$ from $v$ into $H$, then schedule every coordinate infinitely often.
When the scheduled coordinate has a negative cycle, walk to it inside $H$ and traverse it at least once, repeating it until the score from $v$ is at most zero. Otherwise take any edge of $H$.
A coordinate with only zero-weight cycles stays bounded inside $H$, since erasing cycles from a finite walk preserves its weight and leaves a simple path.
Thus no score tends to $+\infty$ on this play, contradicting the choice of strategy. The reverse inclusion follows from $\bigcup_{r\in R}D_r\subseteq\Wexists$.
\end{proof}

\Needspace{5\baselineskip}
\begin{corollary}[Sharp cutoff for the three-letter objective]
\label{cor:three-letter-cutoff}
On every finite arena $A$ over $\Cthree$ with $n\ge1$ vertices, the weights of Theorem~\ref{thm:three-letter-complete} satisfy
\[
  \Vwin(A,W_3)=\Vwin\Bigl(A,\bigcup_{j=1}^{2n-1}D_j\Bigr).
\]
The least initial segment that suffices for all such arenas has length $2n-1$.
\end{corollary}
\begin{proof}
A simple cycle containing $p$ letters $a$, $q$ letters $b$, and $r$ letters $c$ has weight $pj^2-2qj+r$ in coordinate $j$, where $1\le p+q+r\le n$.
For $j\ge2n-1$, a cycle with $p>0$ has positive weight since $pj-2q\ge j-2(n-1)>0$. If $p=0$ and $q>0$, its weight is negative since $r\le n-1<2j$. A cycle consisting only of $c$ has positive weight.
Thus every $j\ge2n-1$ is equivalent to $2n-1$, and Proposition~\ref{prop:cycle-signs} gives the equality.

For sharpness take a forced $n$-cycle labelled $ab^{n-1}$. Each lap adds $j(j-2(n-1))$ to coordinate $j$. The first coordinate with positive gain is $2n-1$, and on this periodic play exactly the coordinates with positive gain tend to $+\infty$.
\end{proof}

Note that Corollary~\ref{cor:three-letter-cutoff} compares winning regions rather than individual plays: on a single Eve vertex with loops $a,b$, always choosing $a$ wins $D_1$, whereas the same arena admits the plays $(ab^m)^\omega$ for all $m\ge1$, on each of which the first coordinate tending to $+\infty$ is $2m+1$.

\section{Open Problems}
\label{sec:discussion}
\label{sec:formalization-open}

Two questions about complete positional objectives remain.

\begin{itemize}
  \item \emph{Higher Borel levels ($\bPi{4}$ and beyond).}
  By Theorem~\ref{thm:three-letter-complete} and duality under continuous preimages, the complement of the fixed objective $W_3$ is $\bPi{4}$-complete. Proposition~\ref{prop:three-letter-memory} shows that its winning player can need infinite memory even on a finite arena. Does some other $\bPi{4}$-complete objective admit positional winning strategies for Eve on every arena? The same existence question is open at $\bSigma{5}$ and at higher Borel levels.

  \item \emph{General binary-alphabet objectives ($|C| = 2$).}
  While Proposition~\ref{prop:binary-pi03} proves that three letters are minimal within the family $\Wexists$, it remains open whether some other positional $\bSigma{4}$-complete objective exists over $\{0, 1\}$ (Remark~\ref{rem:binary-alphabet}).

\end{itemize}

\subparagraph*{Lean~4 formalization.}
The integer-score positionality theorem is formalized end to end (via Appendix~\ref{sec:finite-lists}), together with the Borel bounds of Section~\ref{sec:borel} and the opponent-memory lower bounds of Section~\ref{sec:finite-arenas}. For Theorem~\ref{thm:main}, Lean checks selected steps of the paper proof in Sections~\ref{sec:union-targets} and~\ref{sec:block-transfer}. Declaration mappings and build instructions appear in the repository README at \href{https://github.com/Lampese/positional-union}{\texttt{github.com/Lampese/positional-union}}.

%% file: sections/09-ai-disclosure.tex
\section*{Disclosure of AI Tool Use}
Large language model assistants were used for mathematical exploration, checking proof steps, drafting and debugging Lean~4 code, manuscript drafting, LaTeX editing and TikZ figure layout. OpenAI Codex proposed and developed the height-slice and block-to-arena arguments in Sections~\ref{sec:union-targets} and~\ref{sec:block-transfer} and wrote the associated Lean checks. Model assistance also included cross-checking the three-letter quadratic reduction. The coordinate reduction and sharp cutoff in Section~\ref{sec:finite-coordinates} were proposed by a language model and reviewed by the author. The accompanying Lean~4 repository documents the machine-checked results and the commands for reproducing them.

%% file: sections/04-finite-lists.tex
\section{A Direct Proof for Countable Integer Scores}
\label{sec:finite-lists}

The positionality part of Corollary~\ref{cor:score-disjunction} also has a direct proof over the original alphabet $C$ using integer weights. This is the proof formalized in Lean~4. We first record the single-step strategy compression lemma, then construct ordered targets directly for $W = \Wexists$ using the certificates and marked maps of Section~\ref{sec:union-targets}.

\subsection{Minimum-History Strategy Compression}

\begin{lemma}[Minimum-history strategy compression]
\label{lem:strategy-compression}
Let $W \subseteq C^\omega$ be a prefix-independent objective and let $A$ be a set-sized arena over $C$.
Suppose every $C$-labelled multigraph $G$ satisfying $W$ admits a homomorphism into some well-ordered, target-down monotone, $W$-sound ordered target $(U, \le, E_U)$.
Then $W$ is uniformly positional for Eve on $A$.
\end{lemma}

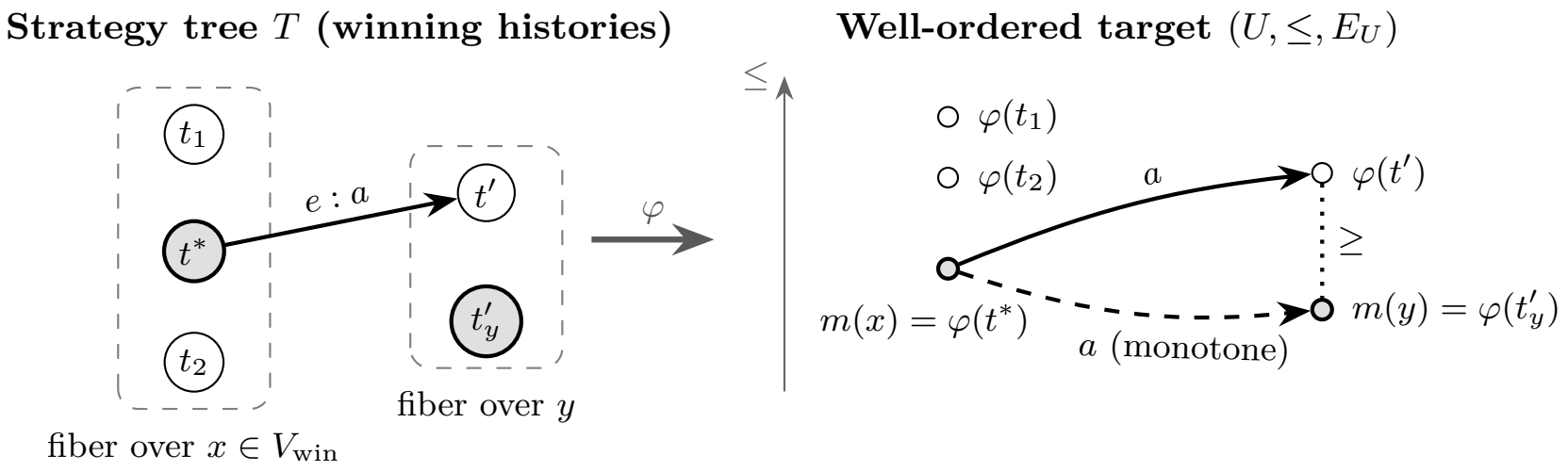
\begin{figure}[b]
  \centering
  \begin{tikzpicture}[
    >=Stealth,
    scale=0.82,
    transform shape,
    node/.style={circle,draw,inner sep=1.7pt,font=\footnotesize},
    minnode/.style={circle,draw,fill=black!12,inner sep=1.7pt,font=\footnotesize,thick},
    lbl/.style={font=\footnotesize}
  ]
    \node[font=\small\bfseries] at (1.55,3.25) {Strategy tree $T$ (winning histories)};
    \node[node] (t1) at (0.3,2.35) {$t_1$};
    \node[minnode] (tmin) at (0.3,1.35) {$t^*$};
    \node[node] (t2) at (0.3,0.4) {$t_2$};
    \draw[draw=black!50,dashed,rounded corners=4pt] (-0.35,0.0) rectangle (0.95,2.75);
    \node[lbl,below] at (0.3,-0.08) {fiber over $x \in \Vwin$};

    \node[node] (tp) at (2.8,1.85) {$t'$};
    \node[minnode] (ymin) at (2.8,0.75) {$t'_y$};
    \draw[draw=black!50,dashed,rounded corners=4pt] (2.15,0.35) rectangle (3.45,2.25);
    \node[lbl,below] at (2.8,0.27) {fiber over $y$};

    \draw[->,thick] (tmin) -- node[lbl,above,sloped] {$e : a$} (tp);

    \draw[->,very thick,black!65] (3.70,1.45) -- node[lbl,above] {$\varphi$} (4.75,1.45);

    \node[font=\small\bfseries] at (8.2,3.25) {Well-ordered target $(U, \le, E_U)$};
    \draw[->,black!60] (5.35,0.15) -- (5.35,2.85) node[lbl,left] {$\le$};

    \node[node] (ut1) at (6.75,2.50) {};
    \node[lbl,right] at (6.88,2.50) {$\varphi(t_1)$};
    \node[node] (ut2) at (6.75,1.98) {};
    \node[lbl,right] at (6.88,1.98) {$\varphi(t_2)$};
    \node[minnode] (mx) at (6.75,1.20) {};
    \node[lbl,below] at (6.55,1.02) {$m(x) = \varphi(t^*)$};

    \node[node] (utp) at (9.95,2.02) {};
    \node[lbl,right] at (10.08,2.02) {$\varphi(t')$};
    \node[minnode] (my) at (9.95,0.85) {};
    \node[lbl,right] at (10.08,0.85) {$m(y) = \varphi(t'_y)$};

    \draw[->,thick] (mx) to[bend left=8] node[lbl,above,sloped,pos=0.58] {$a$} (utp);
    \draw[->,thick,dashed] (mx) to[bend right=12] node[lbl,below,sloped,pos=0.66] {$a$ (monotone)} (my);
    \draw[dotted,thick] (utp) -- node[lbl,right] {$\ge$} (my);
  \end{tikzpicture}
  \caption{Minimum-history strategy compression (Lemma~\ref{lem:strategy-compression}). Choosing the minimum-image history $t^* = t_{\min}(x)$ in the fiber of each $x \in \Vwin$ maps every $\tau$-consistent step $e : x \xrightarrow{a} y$ into $m(x) \xrightarrow{a}_U \varphi(t')$, and target-down monotonicity compresses the endpoint from $\varphi(t')$ down to $m(y) \le \varphi(t')$.}
  \label{fig:strategy-compression}
\end{figure}

\begin{proof}
Write $\Vwin = \Vwin(A, W)$.
For each $v_0 \in \Vwin$, fix a general strategy $\sigma_{v_0}$ for Eve winning from $v_0$.
We first note a continuation property: if $h \in \mathrm{Hist}_A(v_0, x)$ is $\sigma_{v_0}$-consistent, then $x \in \Vwin$.
Indeed, the residual strategy $\sigma'(h') = \sigma_{v_0}(h \cdot h')$ for histories $h'$ starting at $x$ ensures that every $\sigma'$-consistent infinite play $\pi$ from $x$ prepends to a $\sigma_{v_0}$-consistent play $h \cdot \pi$ from $v_0$, so $\lbl(h)\lbl(\pi) \in W$ and hence $\lbl(\pi) \in W$ by prefix independence.

Form the disjoint-union strategy tree $T$ as the $C$-labelled multigraph whose vertices are triples $(v_0, x, h)$ with $v_0 \in \Vwin$, $x \in V(A)$, and $h \in \mathrm{Hist}_A(v_0, x)$ consistent with $\sigma_{v_0}$, and whose edges from $t = (v_0, x, h)$ correspond to all arena edges $e \in E(A)$ with $\src(e) = x$ that respect $\sigma_{v_0}$ at $h$ (meaning $e = \sigma_{v_0}(h)$ if $x \in V_E$, and unconstrained if $x \in V_A$), leading to $(v_0, \tgt(e), h \cdot e)$ with label $\lbl(e)$.
Since $A$ is set-sized, $T$ is a set-sized $C$-labelled multigraph.
Every infinite path $\pi_T$ in $T$ stays in a single tree component rooted at some $v_0 \in \Vwin$; starting from $t_0 = (v_0, x_0, h_0)$, its projection $\pi_A$ to $A$ prepends to the $\sigma_{v_0}$-consistent play $h_0 \cdot \pi_A$ from $v_0$, so $\lbl(h_0)\lbl(\pi_A) \in W$ and thus $\lbl(\pi_T) = \lbl(\pi_A) \in W$ by prefix independence.
Hence $T \models W$.

By hypothesis, there is a well-ordered, target-down monotone, $W$-sound target $(U, \le, E_U)$ and a homomorphism $\varphi : T \to U$.
By the continuation property, every vertex $(v_0, x, h)$ of $T$ has $x \in \Vwin$.
Conversely, for every $x \in \Vwin$, the fiber $F(x) = \{t = (v_0, x, h) \in V(T)\}$ is nonempty because it contains the empty-history node $(x, x, \epsilon)$.
Since $(U, \le)$ is well-ordered, the image $\varphi(F(x)) \subseteq U$ has a least element
\[
  m(x) \;=\; \min \{ \varphi(t) \mid t \in F(x) \}.
\]
For each $x \in \Vwin$, choose a representative $t_{\min}(x) = (v_0(x), x, h_{\min}(x)) \in F(x)$ attaining $m(x)$.
Define a positional strategy $\tau$ for Eve on $A$ by setting $\tau(x) = \sigma_{v_0(x)}(h_{\min}(x))$ for $x \in V_E \cap \Vwin$, and choosing an arbitrary outgoing edge for $x \in V_E \setminus \Vwin$ (possible because $A$ has no sinks).

We verify that $\tau$ wins from every $v_0 \in \Vwin$ (Figure~\ref{fig:strategy-compression}).
Take any $x \in \Vwin$ and any edge $e : x \xrightarrow{a} y$ in $A$ compatible with $\tau$ (so $e = \tau(x)$ if $x \in V_E$).
By definition of $\tau$, $e$ is also compatible with $\sigma_{v_0(x)}$ at $h_{\min}(x)$, so $T$ contains an $a$-labelled edge from $t^* = t_{\min}(x)$ to $t' = (v_0(x), y, h_{\min}(x) \cdot e)$.
Thus $y \in \Vwin$ and $t' \in F(y)$, which gives $m(y) \le \varphi(t')$.
Since $\varphi$ is a homomorphism, $m(x) = \varphi(t^*) \xrightarrow{a}_U \varphi(t')$; by target-down monotonicity of $U$, it follows that $m(x) \xrightarrow{a}_U m(y)$.

Now let $\pi = (v_n, e_n)_{n \in \N}$ be any $\tau$-consistent infinite play starting at $v_0 \in \Vwin$.
By induction on $n$, every $v_n$ belongs to $\Vwin$ and satisfies $m(v_n) \xrightarrow{\lbl(e_n)}_U m(v_{n+1})$.
Thus $(m(v_n))_{n \in \N}$ is an infinite path in $U$ carrying the same label word $\lbl(\pi)$.
By $W$-soundness of $U$, $\lbl(\pi) \in W$.
\end{proof}

\subsection{The Finite-List Certificate}

Fix a countable family of integer weights $w_i : C \to \Z$ and write $W = \Wexists$. Fix a coordinate $i$ and certificates $P_q$ for $q\in\N$. Adjoin to each $P_q$ a greatest element $\top$ as a singleton summand. A step from $\top$ to a real entry is strict, one from a real entry to $\top$ is forbidden, and $\top$ to $\top$ has comparison zero. A state consists of a height $h\in\N$ and $h+1$ slots $x_q\in P_q\cup\{\top\}$ indexed by $0\le q\le h$. Read $x_q=\top$ for $q>h$. Order states by height and then lexicographically by their slots. This is a well-order since each fixed height uses a finite lexicographic product of well-orders.

For an $a$-step from $(h,x)$ to $(h',y)$, first compare the energy slack $\delta=h+w_i(a)-h'$ with zero. If $\delta\ne0$, its sign decides the step. At zero slack, scan the slot comparisons in increasing order of $q$. The first nonzero sign decides the step, and the result is zero if every slot ties. Only the slots up to $\max(h,h')$ need to be read.

\begin{lemma}[Finite-list stability]\label{lem:list-stability}
These states and comparisons form a certificate.
\end{lemma}
\begin{proof}
Increasing the source height or decreasing the target height makes the slack of an allowed step positive. With heights fixed, positive slack persists. At zero slack, consider the first slot changed by an endpoint improvement. An earlier strict comparison still decides the scan. Otherwise the changed slot was allowed and the endpoint property there makes it strict.

For stability, discard an initial segment so that every step is allowed. By prefix independence the remaining word $a$ is still outside $W$. Write $h_n$ for the heights along it. The integer slacks $\delta_n\ge0$ satisfy
\[
 S_i^a(n)=h_n-h_0+\sum_{t<n}\delta_t .
\]
Since $h_n\ge0$, infinitely many positive slacks would force $S_i^a(n)\to+\infty$. Hence the slacks eventually vanish. Some bound $B\in\N$ satisfies $h_n\le B$ infinitely often, since otherwise the same identity would again give $S_i^a(n)\to+\infty$.

For each fixed $q$ its slot comparisons are eventually zero. Induct on $q$. Once the slack and all earlier comparisons are zero, an allowed scan must have an allowed comparison at $q$. Stability of the padded certificate $P_q\cup\{\top\}$ makes these comparisons eventually zero as well. Choose a time after which this holds simultaneously for $q=0,\ldots,B$ and the slack stays zero.

At each later return to $h_n\le B$, every slot beyond $B$ is $\top$. This property propagates backwards on the chosen tail. Indeed, if every target slot beyond $B$ is $\top$, none of those comparisons can be strict. The earlier slots tie, so an allowed scan must tie everywhere. Only $\top$ can make an allowed step into $\top$, hence all source slots beyond $B$ are also $\top$. Working back from arbitrarily late returns proves that all sufficiently late steps tie.
\end{proof}

\subsection{Gluing Tight Slices}

Let $G$ be $k$-marked and suppose $h:V(G)\to\N$ satisfies $h(v)\le h(u)+w_i(a)$ on every edge $e:u\xrightarrow{a}v$. The \emph{tight slice} $H_q$ keeps the vertices of height at least $q$ and the edges between them attaining equality. It inherits their old marks and adds mark $k$ to every edge landing at height $q$.

\begin{lemma}[Slice gluing]\label{lem:list-gluing}
If each tight slice $H_q$ admits a $(k+1)$-marked map, then $G$ admits a $k$-marked map.
\end{lemma}
\begin{proof}
Use the tagged certificate of the slice map in slot $q$, and write its value at $u$ as $x_q(u)=(p_q(u),r_q(u))$ when $q\le h(u)$. At vertex $u$ use the state of height $h(u)$ with real entries $x_0(u),\ldots,x_{\ell(u)}(u)$, then $\top$ in all remaining slots, where
\[
 \ell(u)=\min\bigl(\{h(u)\}\cup\{q\le h(u):r_q(u)<k\}\bigr).
\]
Use $r_{\ell(u)}(u)$ as the outer tag. Lemma~\ref{lem:list-stability} gives the certificate for these states.

An edge $e:u\xrightarrow{a}v$ with positive slack is strict. On a tight edge put $m=\min(\ell(u),\ell(v))$. For $q\le m$ the edge lies in $H_q$, so every common slot comparison is allowed. If any is strict, the list step is strict. Suppose they all tie. At each common slot the two tags then agree on a mark absent from that slice edge. If $\ell(u)<\ell(v)$, the next slot compares $\top$ to a real entry and is strict.

It remains to consider $m=\ell(v)\le\ell(u)$. The common tag $j$ at $m$ belongs to $\{0,\ldots,k\}$. If $j=k$, the target could only have stopped because $h(v)=m$. The edge would then carry mark $k$ in $H_m$, contradicting its absence. Thus $j<k$, so the source also stops by $m$. Both lists end there, both outer tags equal $j$, and this old mark is absent from $M(e)$. This gives an admissible edge, including at $k=0$, where the last case is impossible.
\end{proof}

\subsection{A Losing Path in Every Graph without a Map}

Use the bad core and the positive-length paths visiting all active marks given by Lemma~\ref{lem:union-core}.

\begin{theorem}[Graph universality]\label{thm:graph-universality}
Every set-sized $C$-labelled graph satisfying $W$ admits a map at arity zero.
\end{theorem}
\begin{proof}
Suppose such a graph is bad. Start at a vertex of its bad core and restrict to its cone there. We build a path in stages, in a rooted graph all of whose cones are bad. Each active mark records a coordinate $j$, a potential $h$ and a level $q$. The current edges are tight for that potential, stay at heights at least $q$, and carry the mark exactly when they land at $q$. Initially there are no marks.

Schedule each coordinate infinitely often. At each stage walk a positive finite path visiting all active marks, then restrict to the cone of its endpoint $u$. If the scheduled coordinate $j$ is already active, proceed to the next stage. Otherwise consider the weights $\wt_j(p)$ of finite paths starting at $u$. If they are unbounded below, extend the path until its total $j$-score since the start of the construction is at most zero. Continue in the cone of the new endpoint.

If the weights are bounded below at $u$, they are bounded below at every reachable $v$, by prepending a path from $u$ to $v$. Define $h(v)=\max\{-\wt_j(p):p\text{ starts at }v\}$. Integrality and the empty path give a nonnegative integer maximum. Prepending an edge gives $h(v')\le h(v)+w_j(a)$ on $v\xrightarrow{a}v'$. The cone is bad, so Lemma~\ref{lem:list-gluing} gives a bad tight slice $H_q$. Walk to a vertex of its bad core \emph{in the current cone}, where all earlier tightness conditions still hold. Now restrict to the cone of that vertex inside the new core and activate the mark $(j,h,q)$.

The resulting path is infinite since every stage takes at least one edge. After $j$ is activated, tightness makes $S_j^a-h$ constant along the remaining path and every later stage visits an edge landing at $h=q$. Thus the score returns to one fixed value infinitely often. A coordinate never activated has score at most zero at infinitely many of its scheduled stages. Every coordinate fails to tend to $+\infty$, contradicting $G\models W$.
\end{proof}

\begin{proof}[Direct proof of the positionality assertion of Corollary~\ref{cor:score-disjunction}]
At arity zero the map of Theorem~\ref{thm:graph-universality} sends every edge to a strict step. The strict edges form a well-ordered, target-down monotone, $W$-sound target. Since $W$ is prefix-independent, Lemma~\ref{lem:strategy-compression} gives one positional strategy winning throughout Eve's winning region.
\end{proof}

\begin{corollary}[Finite disjunctions]\label{cor:finite-disjunction}
For any $d\ge1$ and weights $w_0,\ldots,w_{d-1}:C\to\Z$, the disjunction of their $d$ sum-to-infinity objectives is uniformly positional on every set-sized arena.
\end{corollary}
\begin{proof}
Use the countable family $w'_n=w_{n\bmod d}$ in Corollary~\ref{cor:score-disjunction}. Repeating a weight repeats its partial sums, so the winning objective is the same.
\end{proof}

\begin{corollary}[Cardinal-universal targets]\label{cor:cardinal-universal}
For each cardinal $\kappa$ there is a well-ordered, monotone, $\Wexists$-sound target into which every $C$-labelled graph $G\models\Wexists$ with $|V(G)|<\kappa$ admits a homomorphism.
\end{corollary}
\begin{proof}
Fix a set $A$ of cardinality $\kappa$. Up to relabelling vertices and merging edges with identical source, label and target, each such graph has a presentation $(S,R)$ with $S\subseteq A$ and $R\subseteq S\times C\times S$. Every path in the presentation lifts to the original graph by choosing an edge for each triple. Take the set of all presentations on $A$ satisfying $\Wexists$. For each, choose a certificate with an arity-zero map by Theorem~\ref{thm:graph-universality}. Well-order the presentations and take the ordered sum of these certificates. Its strict edges form the required target, since each presentation maps into its own summand.
\end{proof}

%% file: sections/appendix.tex
\clearpage
\section{Omitted Proofs for Section~\ref{sec:borel}}
\label{app:omitted}
\label{app:topology}

\begin{proof}[Proof of Proposition~\ref{prop:unit-complete} (Unit-update $\bSigma{4}$-completeness)]
Membership in $\bSigma{4}$ is Proposition~\ref{prop:sigma04-upper}.
For hardness, given $x \in \N^{\N \times \N}$, define stage $n$ recursively: for each $i \le n$, let $p_{i,n} = x(i, n - 1)$ if $n > 0$ and $i < n$, and $p_{i,n} = 0$ otherwise; set $\delta_{i,n} = (+e_i)^{x(i,n) - p_{i,n}}$ if $p_{i,n} \le x(i,n)$ and $(-e_i)^{p_{i,n} - x(i,n)}$ otherwise.
Put $u_n(x) = \delta_{0,n} \delta_{1,n} \cdots \delta_{n,n} \cdot 0$ (whose trailing $0$ ensures $|u_n(x)| \ge 1$) and define $\Phi_{\mathrm{unit}}(x) = u_0(x) u_1(x) \cdots \in \Cunit^\omega$.
Since $|u_n(x)| \ge 1$, the $t$-th letter depends only on $\{x(i, m) \mid i, m \le t\}$, so $\Phi_{\mathrm{unit}}$ is continuous.
At the end of stage $n \ge j$, coordinate $j$ equals $x(j, n)$, and throughout stage $n > j$ coordinate $j$ moves monotonically from $x(j, n - 1)$ to $x(j, n)$, hence stays at least $\min\{x(j, n - 1), x(j, n)\}$.
Consequently, $S_j^{\Phi_{\mathrm{unit}}(x)}(t) \to +\infty \iff x(j, n) \to +\infty$ for every $j \in \N$, so $\Phi_{\mathrm{unit}}^{-1}(\Wexists) = M$.
\end{proof}

\subparagraph*{Disjoint branch selectors.}
For pairwise disjoint selectors $A_i \in \bSigma{3}$ and tests $B_i \in \bPi{3}$, disjointness gives
\[
  \bigcup_{i \in \N}(A_i \cap B_i)
  \;=\; \Bigl(\bigcup_{i \in \N} A_i\Bigr) \cap \bigcap_{i \in \N}(A_i^c \cup B_i).
\]
The two factors on the right belong to $\bSigma{3}$ and $\bPi{3}$ respectively, placing the result in $\bDelta{4}$. For $\bSigma{2}$ selectors, including clopen tags, both factors belong to $\bPi{3}$. Conversely, for $W_3 = \bigcup_{i \ge 1} D_i$, selecting the least diverging coordinate uses the pairwise disjoint sets $D_i \setminus \bigcup_{j < i} D_j$, which belong to $\bDelta{4}$.